\documentclass[final,1p,times]{elsarticle}

\usepackage{amssymb}
\usepackage{lipsum}
\usepackage{graphicx}  
\usepackage{booktabs}  
\usepackage{tabularx}  
\usepackage{multirow}  
\usepackage{array}     
\usepackage{threeparttable} 
\usepackage{amsmath}
\usepackage{algorithm}
\usepackage[noend]{algpseudocode}
\usepackage{algorithmicx}
\usepackage{subcaption}
\usepackage{url}
\usepackage{xcolor}
\usepackage{amsmath,amssymb,amsfonts}
\usepackage{graphicx}
\usepackage{textcomp}
\usepackage{xcolor}
\usepackage[table]{xcolor}
\usepackage{comment}
\usepackage{multirow}
\usepackage{subcaption}
\usepackage{lineno}
\PassOptionsToPackage{hyphens}{url}\usepackage{hyperref}
\usepackage{hhline}

\journal{Transportation Research Part C: Emerging Technologies}

\begin{document}

\begin{frontmatter}



\title{Multi-Observer Assessment of Driving Behavior for Cooperative Traffic Safety}

\author[iitj]{Osho Osho}
\ead{osho.1@iitj.ac.in}

\author[iitj]{Suchetana Chakraborty \corref{cor1}}
\ead{suchetana@iitj.ac.in}

\author[unsw]{Salil S. Kanhere}
\ead{salil.kanhere@unsw.edu.au}

\cortext[cor1]{Corresponding author}

\address[iitj]{Department of Computer Science and Engineering, Indian Institute of Technology Jodhpur, India}
\address[unsw]{School of Computer Science and Engineering, University of New South Wales, Sydney, Australia}
\begin{abstract}

Assessing the behavior of surrounding vehicles is essential for safe maneuvering in connected traffic, yet existing approaches often rely on coarse behavioral categories and assessments from individual observers. This paper presents PeerLens, a multi-observer framework that assigns a continuous behavior score in (0,1] to each vehicle based on kinematic information observable to neighboring vehicles. Each observer extracts five behavioral features, selected based on a survey of 225 road users, using observation windows that adapt to local congestion. A Self-Organizing Map (SOM) discovers behavioral patterns, and the Kullback–Leibler divergence between each pattern and an evolving safe-driving reference is used to derive behavioral scores. A cloud-based aggregation mechanism combines scores reported by multiple observers, accounting for monitoring duration, observer credibility, and proximity, to maintain persistent vehicle ratings. Evaluated on NGSIM US-101, WUT-NGSIM, and a modified Waymo Open Dataset, PeerLens achieves 82--85\% accuracy and macro-F1 in three-level risk classification. With observer-report corruption under 20\%, PeerLens aggregation limits accuracy degradation to 0.3--0.4 percentage points. PeerLens offers continuous, multi-observer assessment of driving behavior to inform risk-aware cooperative maneuvering and traffic management.
\end{abstract}


\end{frontmatter}




\section{Introduction}\label{sec:introduction}

Road traffic is an interdependent system in which each driver's decisions shape the opportunities and constraints of surrounding vehicles \cite{9931406}. Maneuvers such as lane changing, merging, and overtaking depend not only on the maneuvering vehicle but also on how neighboring vehicles respond and the space they leave available ~\cite{9288700,yuksel2021driver, OSHO2026102011}. Figure 1 illustrates this interdependence: a cooperative neighboring vehicle creates an opportunity for a smooth lane change, whereas an aggressive response can constrain the maneuver and introduce uncertainty. Understanding how surrounding vehicles behave is therefore an important input to safe maneuver planning. This need is underscored by evidence linking violations of safe driving practices to approximately 56\% of road accidents ~\cite{ashraf2019catastrophic,tsala2021depth}.


\begin{figure}
    \centering
    \includegraphics[width=0.7\linewidth]{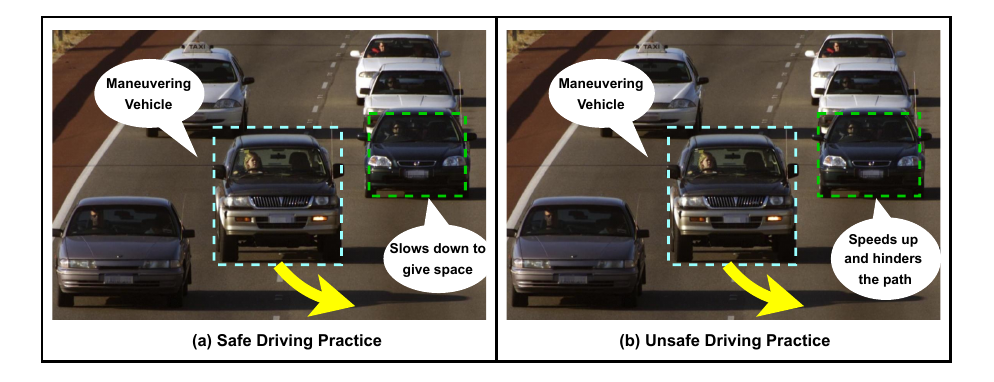}
    \caption{Illustration of cooperative and aggressive surrounding vehicle behavior during a lane-change maneuver.}
    \label{fig:intropic}
\end{figure}

Existing approaches to driving behavior assessment primarily rely on discrete classification or continuous scoring, each with distinct limitations. Discrete approaches categorize drivers into classes such as safe, normal, or aggressive ~\cite{shi2022automatic}, often overlooking behavioral variations within a class and distinctions between drivers near class boundaries. Continuous scoring offers finer-grained characterization beyond categorical labels ~\cite{nadimi2024calculating, LIM201899}. However, existing scoring approaches predominantly rely on a single observer, such as an in-vehicle sensor, smartphone, or roadside camera ~\cite{10847634,meyer2025systematic, chai2024enhancing, BACHUTE2021100164, CHETOUANE2022100377, LOU2016356}. Consequently, assessments are constrained by the observer's coverage, observation duration, and measurement uncertainty, which can limit their reliability in dynamic traffic interactions. Furthermore, many approaches assess behavior either retrospectively or within predefined observation windows ~\cite{10540299, zhang2025adaptive}, thereby imposing a uniform temporal scale of observation irrespective of the dynamics of surrounding traffic. In interaction-rich traffic, a short window may provide insufficient evidence to reliably characterize behavioral patterns, whereas in relatively stable traffic, a longer window may incorporate observations that are less representative of a vehicle's current behavior. This mismatch between observation duration and traffic dynamics can compromise the relevance of behavioral assessments ~\cite{10252012, ZHU2017172}. These limitations motivate a scoring framework that combines observations from multiple viewpoints while adapting observation duration to local traffic conditions, without imposing substantial computational overhead \cite{LI202148,zhao2026risk}. Building on these discussions, this work seeks to address the following key research questions (RQs):
\begin{itemize}
    \item \textbf{RQ1:} How can driving behavior be quantified continuously at fine granularity to capture variations in behavioral risk?
    \item \textbf{RQ2:} To what extent can assessments from multiple observers improve scoring reliability and mitigate the limitations of individual viewpoints?
    \item \textbf{RQ3:} How can observation windows adapt to local traffic conditions to balance the amount and relevance of behavioral evidence?
\end{itemize}

To address these questions, we propose PeerLens, a peer-based framework for continuous driving behavior assessment through distributed observations. In PeerLens, equipped vehicles act as Observer Vehicles (OVs), monitoring surrounding vehicles, referred to as Surrounding Observees (SOs), within their sensing range. Each OV collects trajectory observations over a congestion-adaptive window and extracts five kinematic features to characterize each SO's behavior. To discover recurring behavioral patterns without risk-category supervision, a Self-Organizing Map (SOM) organizes the observed feature vectors into behavioral prototypes. These prototypes are scored against a safe-driving reference initialized from safe-labeled training instances. The Kullback–Leibler (KL) divergence between the prototypes and the evolving safe-driving reference is mapped to a bounded score in (0, 1], where lower scores indicate greater deviation from the reference behavior. Individual assessments are then aggregated at a cloud service using weights that account for observation duration, observer credibility, and proximity. The aggregated score is incorporated into a long-term vehicle rating through an exponential moving average. By integrating assessments from multiple observers, PeerLens aims to provide a more representative characterization of surrounding vehicle behavior to inform cooperative maneuver decisions.

\begin{enumerate}

\item  We propose a peer-based framework that combines independently generated behavioral assessments from multiple observing vehicles, addressing the limitations of relying on a single viewpoint for characterizing surrounding driving behavior.

\item We develop a congestion-responsive observation-window mechanism that adjusts the duration of behavioral evidence collection within predefined bounds, accounting for variations in local traffic conditions.

\item We develop a SOM–KL-based scoring mechanism that characterizes behavioral deviation from an evolving safe-driving reference through bounded, continuous scores.

\item We conduct extensive evaluations on NGSIM, WUT-NGSIM, and a modified Waymo dataset, demonstrating PeerLens's effectiveness and robustness across diverse traffic environments.

\end{enumerate}

The remainder of the paper is organized as follows. Section~\ref{sec:relatedwork} reviews existing approaches to driving behavior assessment. Section~\ref{sec:userstudy} presents the user study conducted to identify behavioral indicators. Section~\ref{sec:methodology} details the proposed \textit{PeerLens} framework. Section~\ref{sec:evaluation} describes the dataset and evaluation setup, and Section~\ref{sec:results} presents the experimental results and analysis. Finally, Section~\ref{sec:conclusion} concludes the paper.

\section{Related Work} \label{sec:relatedwork}

Prior work relevant to PeerLens falls into three areas: vehicle-interaction analysis, driving-behavior characterization and scoring, and connected- or cooperative-vehicle-based assessment. These directions examine how vehicles interact, how driving behavior is characterized or quantified, and how information from connected vehicles can support behavioral assessment.

\subsection{Vehicle Interaction Analysis and Surrounding Vehicle Behavior}

Several studies incorporate interactions with surrounding vehicles into behavioral analysis. Xu et al.~\cite{xu2023surrounding} integrated neighboring vehicle information into trajectory representations to identify abnormal lane-changing behavior. Jia et al.~\cite{jia2024dynamic} employed relative traffic indicators, including time headway and time-to-collision, to characterize driving styles and assess associated risks. Similarly, Guo et al.~\cite{guo2024dynamicgraph} modeled multi-vehicle lane-changing interactions using dynamic traffic graphs to capture evolving vehicle relationships and assess scenario risk. Although these studies model interaction-dependent behavior, they do not explicitly provide persistent, vehicle-level scores aggregated from independent observer perspectives.

\subsection{Driving Behavior Characterization and Scoring}

Driving behavior characterization has been explored through driver profiling, behavioral classification, and quantitative scoring. Approaches that classify drivers into predefined categories, such as safe, normal, or aggressive, provide broad characterizations of behavioral tendencies \cite{shi2022automatic,abou2020application,li2025representing,INDAH2025100719}, whereas scoring-based approaches offer finer-grained representations of behavioral variations \cite{10847634,meyer2025systematic,10540299}. Kar et al.~\cite{8746461} detected driving anomalies, including sudden acceleration, deceleration, and abrupt maneuvers, using RPM and gyroscope data, and computed the Ottoo Score through covariance-based fusion of anomaly rates. Xu et al.~\cite{xu2021eco} assessed eco-driving behavior by estimating CO\textsubscript{2} emissions using the MOVES model and generated scores ranging from 0 (high emissions) to 100 (low emissions). Lopez et al.~\cite{8410904} proposed a Genetic Programming (GP)-based framework that learns interpretable regression functions from human-labeled trip data to compute continuous driving risk scores based on risky maneuvers. Catelan et al.~\cite{catalan2024automatic} utilized IMU data and machine learning models to classify desirable and undesirable bus maneuvers and derived driver scores from the proportion of undesirable events. Moslem et al.~\cite{moslem2024novel} employed a Spherical Fuzzy Analytic Hierarchy Process (SFAHP) to prioritize critical driving behaviors according to their perceived impact on road safety. Yuksel et al.~\cite{yuksel2021driver} proposed a fuzzy logic-based risk assessment framework using accelerometer and gyroscope data to evaluate sudden accelerations, decelerations, and sharp turns. Das et al.~\cite{dribe2023} introduced DriBe, a smartphone-based system that combines IMU measurements with video-derived contextual features within a deep neural network to generate driving behavior scores on a five-point scale. Seo et al.~\cite{seo2022driving} applied sparse Non-Negative Matrix Factorization (NMF) to aggressive driving behavior frequencies to extract latent risk factors and compute trip-level scores. PTARL~\cite{10.1145/3219819.3219985} generated temporal driver embeddings from GPS-derived state-transition graphs and employed Support Vector Regression (SVR) to predict safety scores in the range (0,1]. Guo et al.~\cite{guo2025assessing} proposed a Principal Component Analysis (PCA) and Technique for Order Preference by Similarity to Ideal Solution (TOPSIS)-based framework that aggregates trajectory-derived behavioral indicators into continuous driving risk scores. These methods differ in sensing modalities, scoring formulations, and assessment granularity. PeerLens complements them by deriving continuous scores from observations of surrounding vehicles rather than relying solely on an individual driver's data or trip-level summaries.

\subsection{Connected and Cooperative Vehicle-Based Assessment}

Connected vehicle technologies enable behavioral characterization using data collected beyond an individual vehicle's sensing perspective. Hong et al.~\cite{hong2020connectedassessment} developed a driver behavior assessment and recommendation framework that compares driving patterns against a safe-driving reference and incorporates the resulting assessments into a connected traffic environment. Mohammadnazar et al.~\cite{mohammadnazar2021bsmdrivingstyle} investigated driving-style characterization using connected-vehicle data, demonstrating its potential for large-scale behavioral analysis. Research on cooperative perception and multi-vehicle interaction assessment has also emphasized the value of integrating information from multiple vehicles for improved traffic awareness and safety~\cite{xiong2023multivehicle}.

However, these approaches primarily focus on sharing vehicle-state or perception information, identifying interaction risks, or characterizing driving styles. The consolidation of independent behavioral assessments of the same vehicle from multiple observers remains insufficiently addressed. Such consolidation must account for differences in observation duration, observer credibility, and spatial relevance, while reconciling potentially inconsistent reports. PeerLens addresses this gap by aggregating decentralized observer assessments into consistent, persistent vehicle-level ratings that can be updated as new observations become available, supporting informed and safety-oriented decisions in cooperative traffic environments.

\section{User Study}\label{sec:userstudy}

\begin{figure}[!t]
    \centering
    \includegraphics[width=0.7\linewidth]{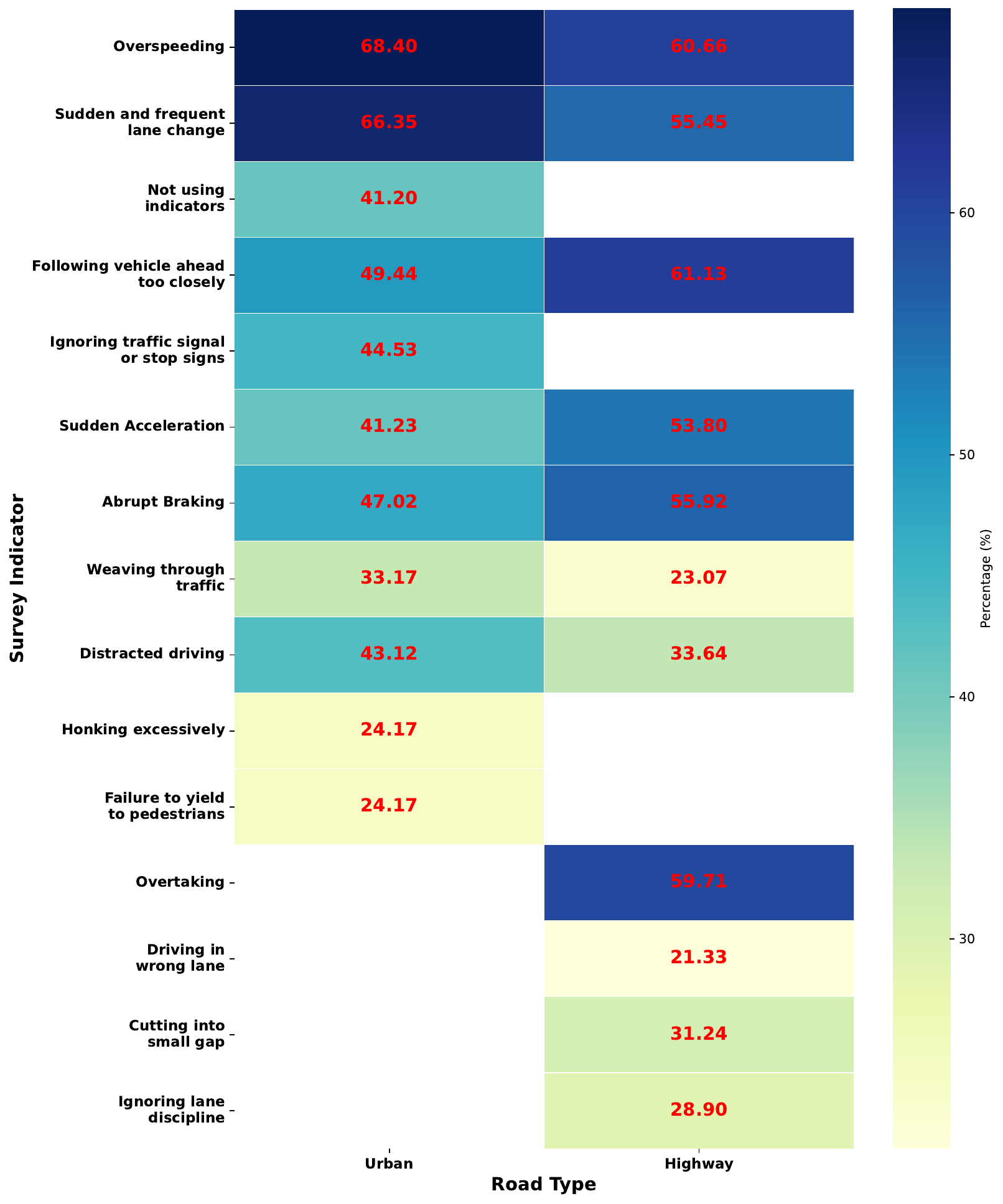}
    \caption{User-study responses identifying commonly observed unsafe driving behaviors on highways and urban roads. Each cell shows the percentage of respondents who selected a behavior for the corresponding road environment. Blank cells denote behaviors that received no selections.}
    \label{fig:userstudy}
\end{figure}


To understand how road users perceive unsafe behavior in surrounding vehicles, we conducted an online survey using a Google Form distributed through social media and email. The survey received 225 responses from seven countries: India, Australia, the USA, Japan, Germany, Indonesia, and Austria. Of the respondents, 153 were male and 72 were female. Regarding age, 41.2\% were between 18 and 25 years, while 58.8\% were between 26 and 50 years. Driving experience also varied, with 35.5\% reporting less than one year of experience, 41\% reporting 1--5 years, and 23.5\% reporting more than five years. Respondents were asked to identify up to five unsafe driving behaviors they frequently observe on urban roads and highways. Figure~\ref{fig:userstudy} summarizes the responses, with each cell indicating the percentage of respondents who selected a behavior for the corresponding road environment. Blank cells represent behaviors that received no selections for that road type.

Overspeeding emerged as the most frequently reported unsafe behavior in both environments, identified by 68.40\% of respondents on urban roads and 60.66\% on highways. Sudden and frequent lane changes were also widely reported, with 66.35\% of respondents identifying them on urban roads and 55.45\% on highways. These findings highlight the perceived importance of both longitudinal driving behavior and lateral maneuvering in assessing traffic safety. The reported behaviors also exhibited differences across road environments. On highways, respondents more frequently identified tailgating (61.13\%), unsafe overtaking (59.71\%), sudden acceleration (53.8\%), and abrupt braking (55.92\%), reflecting concerns associated with high-speed vehicle interactions and maintaining safe spacing. On urban roads, signal violations (44.53\%), distracted driving (43.12\%), abrupt braking (47.02\%), and tailgating (49.44\%) were frequently reported, reflecting the varied interactions associated with intersections, traffic interruptions, and heterogeneous road users. Overtaking and lane-discipline-related behaviors were also reported more frequently on highways, whereas behaviors such as failure to use turn indicators, ignoring traffic signals or stop signs, excessive honking, and failure to yield to pedestrians were more characteristic of urban driving. Overall, the survey indicates that road users perceive a combination of longitudinal motion characteristics, vehicle spacing, and lateral maneuvering behavior as important indicators of driving risk. These findings inform the selection of behavior-relevant kinematic features described in Section~\ref{sec:features}, which are used in the behavioral assessment framework.

\begin{figure*}[!t]
    \centering
    \includegraphics[width=0.9\linewidth]{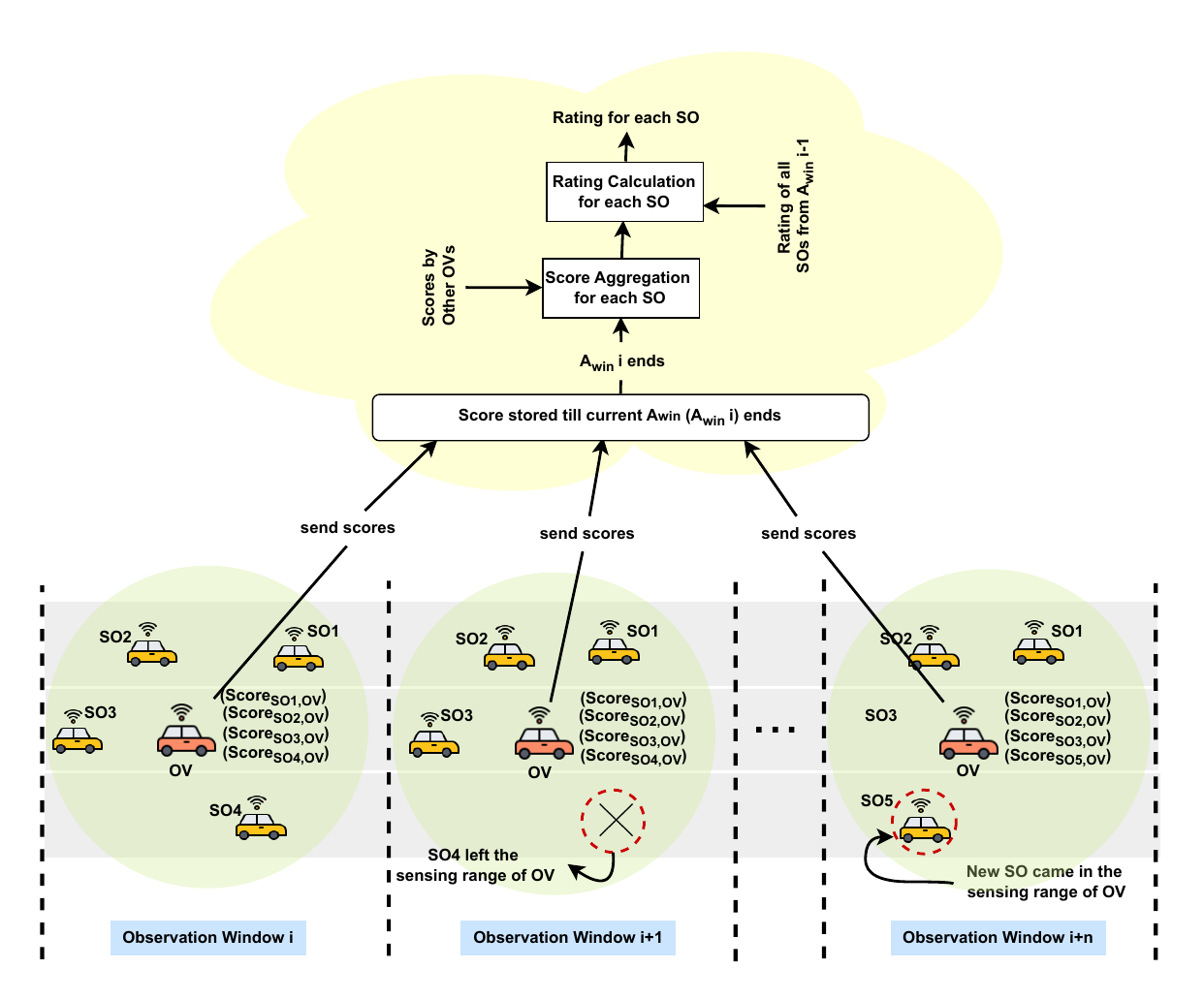}
    \caption{Overview of the proposed peer-based framework, where OVs evaluate surrounding vehicles within adaptive observation windows and transmit scores to the cloud for aggregation and rating updates.}
    \label{fig:meth_part1}
\end{figure*}

\begin{figure*}[!t]
    \centering
    \includegraphics[width=0.9\linewidth]{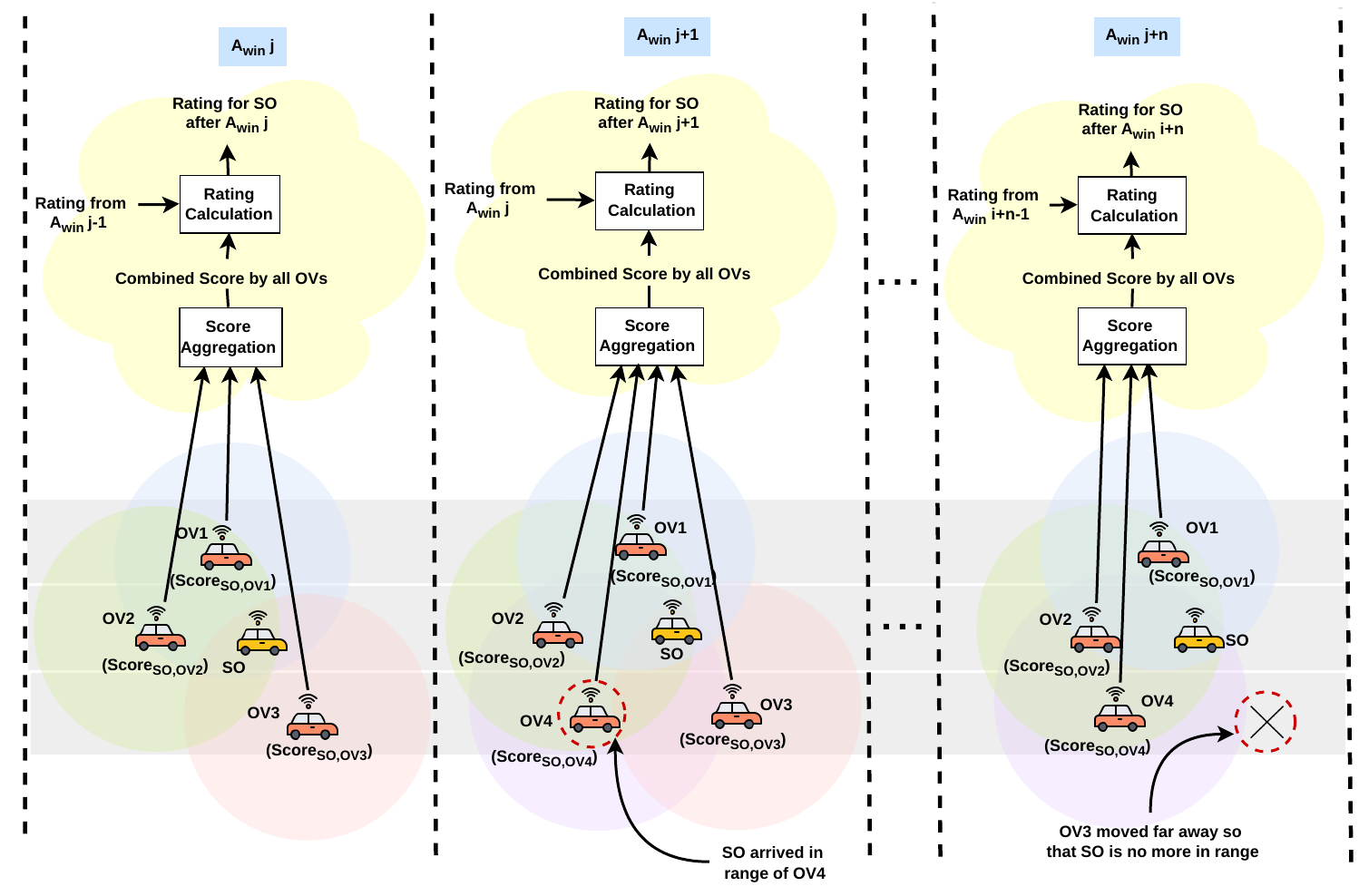}
    \caption{SO-centric view of the framework, where multiple OVs independently assess the SO within their observation windows and the cloud aggregates scores to update its behavior rating.}
    \label{fig:meth_part2}
\end{figure*}

\section{The PeerLens Framework}\label{sec:methodology}

\subsection{Framework Overview and Assumptions}
\label{sec:assumptions}

PeerLens adopts a two-tier architecture for continuous peer-based assessment of driving behavior. Participating vehicles independently assess surrounding vehicles and transmit compact assessments to a cloud-based rating mechanism. A vehicle acts as an Observer Vehicle (OV) when observing and evaluating other vehicles within its perception radius $R$, while a vehicle being assessed is referred to as a Surrounding Observee (SO). These roles are not mutually exclusive, as a vehicle may simultaneously act as an OV and an SO. Each participating vehicle is assigned a unique identifier that serves as its persistent identity, irrespective of its role. This identifier distinguishes the reporting OV from the assessed SO and enables the cloud to associate assessments with the corresponding vehicles across observers and aggregation periods. Each OV collects the kinematic information of its SOs over a locally determined observation window, whose duration adapts to prevailing traffic conditions (Section~\ref{sec:adaptive}). At the end of each window, the OV extracts behavioral features and evaluates them against a safe-driving reference, producing a score in $(0,1]$, where lower scores indicate greater deviation from the reference (Section~\ref{sec:scoring}). The OV also records the monitoring time of each SO, defined as the actual duration for which the SO remains observable within the OV's perception radius during that window. At the end of each observation window, the OV transmits a compact assessment to the cloud, comprising the OV identifier, SO identifier, behavioral score, observation timestamps, and monitoring time. The cloud collects these reports within a fixed-duration aggregation window, denoted by $A_{\mathrm{win}}$. Unlike the locally adaptive observation window, the aggregation window provides a common temporal interval for consolidating assessments from different OVs. Multiple observation windows and reports from different OVs may therefore contribute to the same aggregation window. At the end of each aggregation window, the cloud consolidates multiple reports from the same OV for a given SO into a single observer-level assessment, accounting for their monitoring durations. It then combines assessments from different OVs to update the SO's persistent behavior rating, as described in Section~4.5. By exchanging behavioral assessments rather than raw trajectories, PeerLens limits the information communicated beyond the vehicle while integrating observations from multiple viewpoints. Updated ratings can subsequently be disseminated to nearby vehicles to support informed maneuver decisions. Figures~\ref{fig:meth_part1} and~\ref{fig:meth_part2} illustrate the framework from the observer and observee perspectives, respectively.

\noindent\textbf{System assumptions.}
PeerLens assumes that participating vehicles are equipped with onboard sensing systems, such as radar, LiDAR, or cameras, capable of detecting and tracking surrounding vehicles and estimating their kinematic and lane-related attributes~\cite{ABIKO2026108445,DUBEY2022100275}. The relative-positioning capabilities reported in~\cite{sohail2023radar} motivate a perception range of approximately 100--200~m. Accordingly, PeerLens uses a fixed perception radius of $R=150$~m throughout the experiments. Each vehicle is assumed to retain its unique identifier across observation and reporting activities, enabling consistent identification whether it acts as an OV or an SO.


\subsection{Behavioral Features}
\label{sec:features}

The user study in Section~\ref{sec:userstudy} identifies longitudinal and lateral driving behaviors as prominent indicators of perceived unsafe driving across urban roads and highways (Fig.~\ref{fig:userstudy}). Consistent with established kinematic indicators in driving behavior analysis~\cite{singh2021analyzing,wang2021review,9090320,10885601}, PeerLens considers five complementary features: Lane-Change Rate (LCR), Short-Headway Exposure (SHE), Relative Lateral Deviation (RLD), Acceleration Variation (AV), and Speed Variation (SV). These features characterize lane transitions, close-following behavior, and deviations in vehicle motion relative to surrounding traffic. Following the relative-positioning formulation in~\cite{sohail2023radar}, an OV obtains the range $r_k(u)$, azimuth $\theta_k(u)$, and range rate $\dot{r}_k(u)$ of a SO $k$ at sampling instants separated by $\Delta t$, along with its own speed $v_i(u)$. The observer-relative longitudinal gap and lateral offset are computed as
$G_{ik}(u)=r_k(u)\cos\theta_k(u), \qquad
Y_k(u)=r_k(u)\sin\theta_k(u).$ Here, $G_{ik}(u)$ denotes the longitudinal separation between the OV and SO, not the SO's space headway to its leader. The range rate represents relative velocity along the line of sight and is not, in general, equivalent to the longitudinal speed difference. Assuming vehicles travel in the same direction with negligible lateral relative velocity, the SO's longitudinal speed is approximated as
\[
v_k(u)=v_i(u)+q_{ik}\frac{\dot{r}_k(u)}{\cos\theta_k(u)},
\]
where $q_{ik}=+1$ when the SO is ahead of the OV and $q_{ik}=-1$ when it is behind. Positive range rate denotes increasing separation; consequently, the sign of its contribution to the SO's speed depends on the SO's relative position. Samples with unreliable range-rate measurements or an ill-conditioned angular projection are discarded. The corresponding longitudinal acceleration is estimated from consecutive valid speed samples as
\[
a_k(u)=\frac{v_k(u)-v_k(u-1)}{\Delta t}.
\]

LCR captures the frequency of lane transitions during the SO's monitoring interval. A transition is counted only when two consecutive lane assignments are valid and reliable:
\[
LCR_k=\frac{1}{T_k}
\sum_{u\in\mathcal{L}_k}
\mathbb{1}\left[
\mathrm{lane}_k(u)\neq\mathrm{lane}_k(u-1)
\right],
\]
where $T_k$ is the actual monitoring duration of SO $k$, and $\mathcal{L}_k$ contains valid consecutive lane observations. LCR is expressed as lane changes per second, preventing longer adaptive windows from producing larger values solely because of their duration. SHE characterizes close-following behavior using the SO's space headway to its leader, rather than its observer-relative gap. Let $S_k(u)$ denote the space headway available from the dataset and $v_k(u)$ the SO's longitudinal speed. The corresponding time headway is
\(
h_k(u)=\frac{S_k(u)}{v_k(u)}.
\) SHE is then defined as the fraction of valid observations for which time headway is below 1.5~s:
\[
SHE_k=\frac{1}{|\mathcal{H}_k|}
\sum_{u\in\mathcal{H}_k}
\mathbb{1}\left[h_k(u)<1.5\right],
\]
where $\mathcal{H}_k$ contains valid samples with available space headway and positive longitudinal speed. Time headway provides a speed-normalized measure of following distance and has been examined in car-following and driving-safety studies, although its interpretation and thresholds vary across driving conditions and assessment contexts~\cite{taiebmaimon2001minimum,tscharn2018perceived,biswas2021systematic}. We adopt 1.5~s as an operational threshold, not as a universal boundary for unsafe driving. To contextualize vehicle motion, RLD, AV, and SV quantify the SO's lateral position, acceleration, and speed relative to the corresponding means of the other vehicles observed by the same OV. At each instant, these are defined as
\[
\begin{aligned}
RLD_k(u)=Y_k(u)-\bar{Y}_{-k}(u), \hspace{2em}
AV_k(u)=a_k(u)-\bar{a}_{-k}(u),  \hspace{2em}
SV_k(u)=v_k(u)-\bar{v}_{-k}(u),
\end{aligned}
\]
where $\bar{Y}_{-k}(u)$, $\bar{a}_{-k}(u)$, and $\bar{v}_{-k}(u)$ denote the corresponding means of the reference vehicles observed by the same OV, excluding the target SO. RLD describes the SO's lateral positioning relative to surrounding traffic; it is not interpreted as a direct measure of lane weaving. The three features are summarized using mean absolute deviations over valid samples:
\[
\begin{aligned}
RLD_k=\frac{1}{|\mathcal{V}_k|}
\sum_{u\in\mathcal{V}_k}|RLD_k(u)|, \hspace{2em}
AV_k=\frac{1}{|\mathcal{V}_k|}
\sum_{u\in\mathcal{V}_k}|AV_k(u)|, \hspace{2em}
SV_k=\frac{1}{|\mathcal{V}_k|}
\sum_{u\in\mathcal{V}_k}|SV_k(u)|.
\end{aligned}
\]
Thus, RLD is measured in meters, AV in m/s$^2$, and SV in m/s. Lane identifiers are used only for LCR, while lateral offset is derived from geometric positioning. The resulting feature vector for SO $k$, observed by OV $i$ during window $m$, is
\[
\mathbf{x}_k^{i,m}=
[LCR_k,SHE_k,RLD_k,AV_k,SV_k].
\]
LCR is normalized by monitoring duration, SHE by the number of valid headway samples, and RLD, AV, and SV by averaging over valid observations. Before SOM input, each feature is min-max scaled using the minimum and maximum values estimated from the training data. The same scaling parameters are applied during validation and evaluation to ensure consistent scaling across features with different physical units. These contextual features characterize deviations from contemporaneous traffic, reducing dependence on absolute motion patterns that may vary across road types, speed limits, and traffic conditions. Their reliability, however, depends on the availability of a representative reference group. PeerLens therefore requires at least five valid reference vehicles, excluding the target SO, to compute contextual means. If fewer than five are available, the corresponding SO-window is excluded from the SOM input. This minimum serves as a practical safeguard against unstable estimates from sparsely observed traffic. Lane-change estimation additionally requires reliable lane information. Missing or uncertain lane assignments are not treated as lane changes. LCR is computed only from reliable consecutive lane observations, and at least 80\% lane-observation coverage is required over the SO's monitoring interval. Windows below this threshold are excluded from behavioral scoring to avoid incomplete or potentially misleading feature vectors.

\subsection{Congestion-Adaptive Observation Window}
\label{sec:adaptive}

\begin{figure}[ht]
    \centering
    \begin{subfigure}{.4\textwidth}
        \centering
        \includegraphics[width=\linewidth]{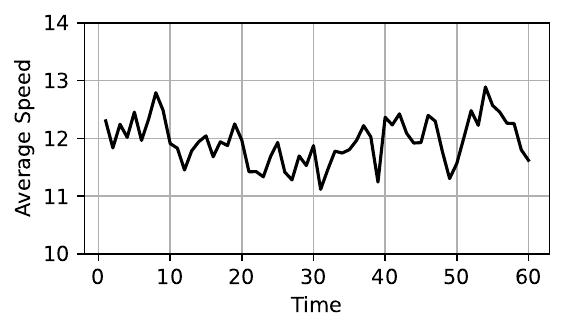}
        \caption{}
        \label{fig:fixed}
    \end{subfigure}
    \begin{subfigure}{.4\textwidth}
        \centering
        \includegraphics[width=\linewidth]{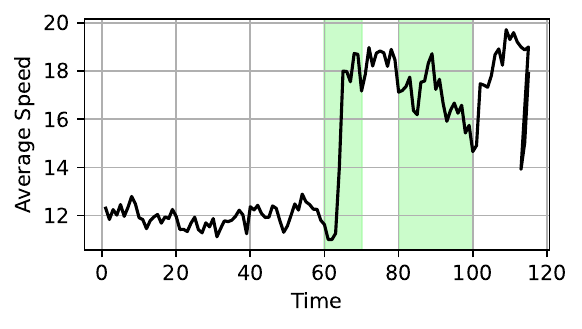}
        \caption{}
        \label{fig:add}
    \end{subfigure}
    \caption{Comparison of fixed and congestion-adaptive observation windows. (a) Fixed-duration observation window. (b) Observation window dynamically adjusted according to prevailing traffic conditions.}
    \label{fig:window}
\end{figure}

Observation-window duration determines the behavioral evidence available for assessment and its timeliness. Short windows may capture insufficient interaction evidence, particularly under congested traffic, whereas excessively long windows delay assessment and may combine observations from different traffic conditions. Fixed-duration windows cannot adequately accommodate these varying interaction dynamics (Fig.~\ref{fig:window}). PeerLens therefore adapts the observation duration according to the congestion perceived by each OV. For OV $i$ during window $m$, let $\mathcal{O}_i^m$ denote the set of observed vehicles within the perception radius $R$, and let $\bar{V}_{i,m}$ denote their mean speed. We define a congestion index as
\[
\rho_{i,m}=\frac{|\mathcal{O}_i^m|}{R},
\qquad
C_{i,m}=
\frac{\rho_{i,m}}
{\max(\bar{V}_{i,m},v_{\min})}.
\]

Here, $v_{\min}$ is a positive speed floor that prevents numerical instability at low speeds or at standstill. The index combines the number of vehicles observed within the perception radius with their mean speed. It is therefore used as a local congestion proxy rather than a conventional roadway-density measure, since it does not explicitly account for lane count or road geometry. The perception radius is fixed at $R=150\,\text{m}$ in our implementation; consequently, the index reflects traffic conditions within this observation range. The initial observation duration is set to $T_0=10\,\text{s}$, as supported by the window-length ablation in Fig.~\ref{fig:window_size_ablation}. To reduce sensitivity to transient fluctuations, the congestion index is smoothed, as
\(
\widetilde{C}_{i,m}
=
\alpha C_{i,m}
+
(1-\alpha)\widetilde{C}_{i,m-1},
\)
where $\alpha$ controls the smoothing response. The next observation duration is adjusted according to the relative change in the smoothed congestion index:
\[
\delta_{i,m}
=
\operatorname{clip}\left(
\beta
\frac{
\widetilde{C}_{i,m}
-
\widetilde{C}_{i,m-1}
}{
\max(\widetilde{C}_{i,m-1},C_0)
},
-\delta_{\max},
\delta_{\max}
\right),
\]
\[
T_{i,m+1}
=
\operatorname{clip}\left(
T_{i,m}(1+\delta_{i,m}),
T_{\min},
T_{\max}
\right).
\]

The clipping operator is defined as
\(
\operatorname{clip}(x,a,b)
=
\min\{b,\max\{a,x\}\}
\). Here, $\beta$ controls the sensitivity of the window to congestion changes, $C_0$ stabilizes the relative-change calculation when the previous congestion index is small, and $\delta_{\max}$ bounds the relative change at each update. The duration bounds $T_{\min}$ and $T_{\max}$ prevent windows from becoming too short to accumulate behavioral evidence or too long to support timely assessment. An increase in congestion extends the observation duration, while a decrease shortens it. If no surrounding vehicle is observed, the current duration is retained until a valid congestion estimate becomes available. The parameters are selected through sensitivity analysis and empirical observation, with $T_0$ providing the initial evidence-collection duration and $\beta$ controlling the responsiveness of subsequent updates. The resulting adaptive mechanism balances evidence accumulation and assessment timeliness while limiting abrupt changes in observation duration.

\subsection{SOM--KL Behavior Scoring}
\label{sec:scoring}

\begin{figure*}[!t]
    \centering
    \includegraphics[width=0.90\textwidth]{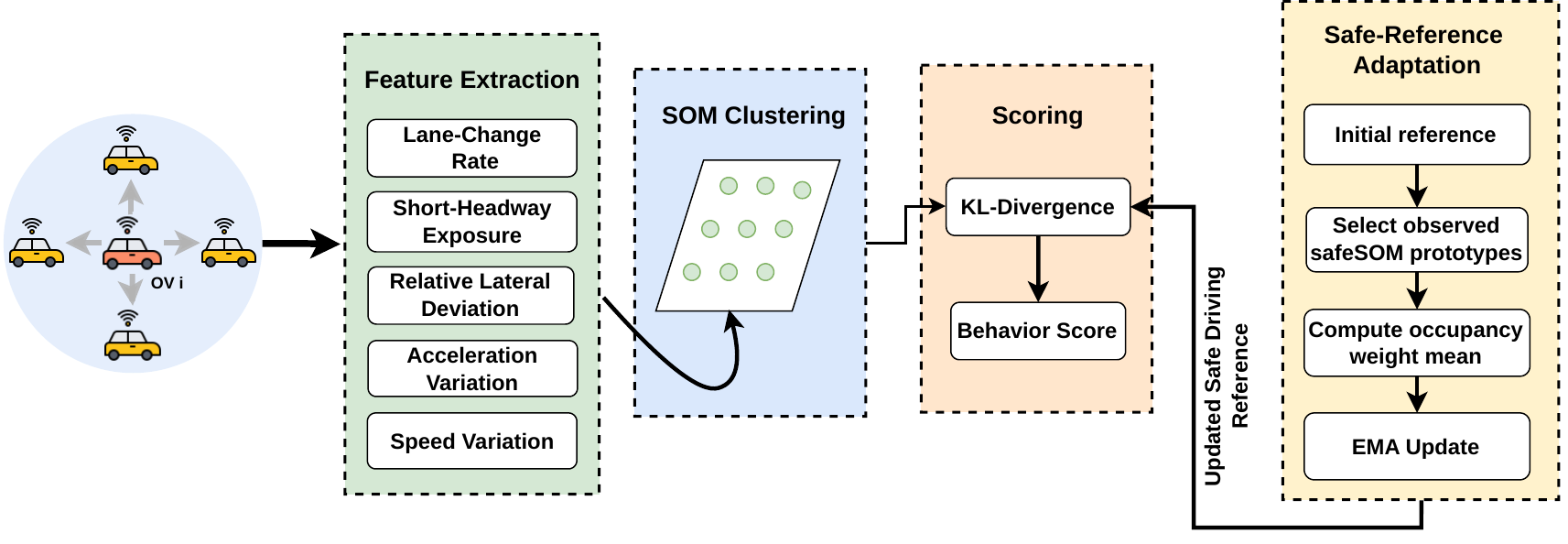}
    \caption{Overview of the PeerLens scoring framework.}
    \label{fig:scoring}
\end{figure*}

\begin{figure*}[!t]
    \centering
    \includegraphics[width=0.60\textwidth]{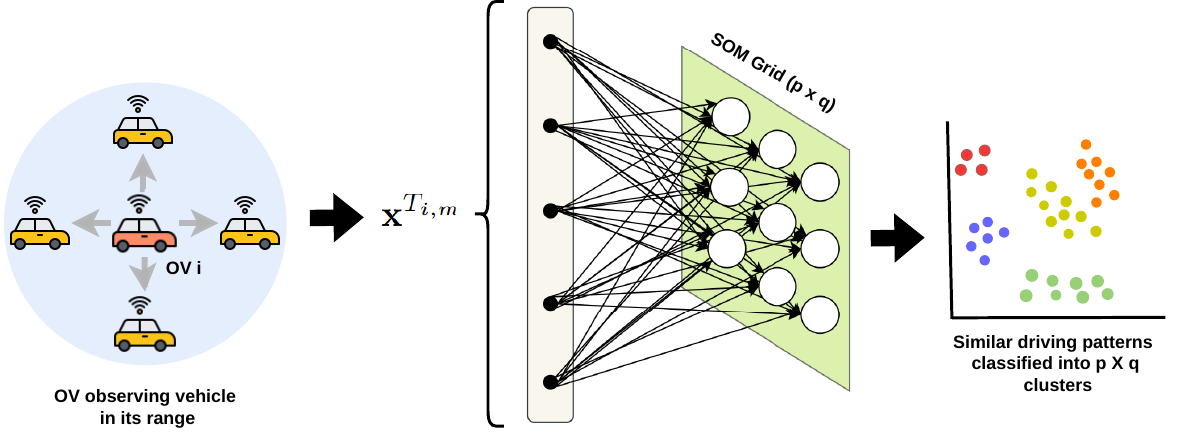}
    \caption{SOM-based behavioral pattern representation.}
    \label{fig:som}
\end{figure*}

PeerLens represents observed driving patterns using a Self-Organizing Map (SOM) and assesses their deviation from a safe-driving reference. The scoring mechanism as shown in Figure \ref{fig:scoring} combines distributional differences in behavioral features with their overall magnitude, producing continuous scores in $(0,1]$ without requiring predefined behavioral risk categories.

\noindent \paragraph{Unsupervised pattern discovery}
Driving patterns vary across traffic conditions, and behavior-specific risk labels are not assumed for individual patterns. PeerLens therefore employs a SOM (see Figure \ref{fig:som} to organize feature vectors into recurring behavioral prototypes. The SOM comprises a $p \times q$ grid of neurons, each associated with a weight vector $\mathbf{w}_j$. An input feature vector $\mathbf{x}$ is assigned to its Best Matching Unit (BMU), $b(\mathbf{x})=\arg\min_j\|\mathbf{x}-\mathbf{w}_j\|_2$. The SOM is trained offline using pooled training feature vectors, and its weights are subsequently fixed and shared across observing vehicles (OVs), providing a common representation for behavioral assessment. Thus, pattern discovery is unsupervised and independent of behavioral risk labels. For each neuron $j$ occupied during observation window $m$, the assigned feature vectors are aggregated into a mean prototype:
\begin{equation}
    \mathbf{p}_{i,m}^{j}
    =
    \frac{1}{n_{i,m}^{j}}
    \sum_{\mathbf{x}\rightarrow j}\mathbf{x},
    \label{eq:som_prototype}
\end{equation}
where $n_{i,m}^{j}$ denotes the number of feature vectors assigned to neuron $j$. Prototype aggregation reduces the influence of isolated fluctuations while retaining the characteristic feature profile of each observed pattern.

\noindent \paragraph{Magnitude-aware deviation from the safe reference}
Each OV maintains a safe-driving reference vector $\mathbf{p}_{i}^{\mathrm{ref}}$. Since the feature vectors are nonnegative but are not probability distributions, they are normalized over the $L=5$ feature dimensions. For a nonnegative vector $\mathbf{z}$, the normalized component is
\begin{equation}
    \widetilde{z}_{l}
    =
    \frac{z_l+\epsilon}
    {\sum_{r=1}^{L}(z_r+\epsilon)},
    \label{eq:feature_normalization}
\end{equation}
where $\epsilon>0$ ensures strictly positive components. This normalization is used only for computing the KL divergence and captures the relative contribution of each feature while discarding the vector's overall magnitude. Consequently, vectors with similar feature compositions but substantially different magnitudes may yield similar divergence values. To address this limitation, PeerLens combines distributional divergence with a magnitude discrepancy computed from the scaled feature vectors before probability normalization. The KL divergence between an occupied prototype and the safe reference is
\begin{equation}
    D_{\mathrm{KL}}
    \left(
    \widetilde{\mathbf{p}}_{i,m}^{j}
    \,\middle\|\,
    \widetilde{\mathbf{p}}_{i}^{\mathrm{ref}}
    \right)
    =
    \sum_{l=1}^{L}
    \widetilde{p}_{i,m,l}^{j}
    \log
    \frac{\widetilde{p}_{i,m,l}^{j}}
    {\widetilde{p}_{i,l}^{\mathrm{ref}}}.
    \label{eq:kl}
\end{equation}
The overall feature magnitude is measured using the $L_1$ norm, $A(\mathbf{z})=\|\mathbf{z}\|_1=\sum_{l=1}^{L}z_l$. The relative magnitude discrepancy is defined as
\begin{equation}
    D_{\mathrm{mag}}
    =
    \left|
    \log
    \frac{A(\mathbf{p}_{i,m}^{j})+\epsilon}
    {A(\mathbf{p}_{i}^{\mathrm{ref}})+\epsilon}
    \right|.
    \label{eq:magnitude_deviation}
\end{equation}
This term captures relative differences in overall feature magnitude. The combined deviation is $D_{i,m}^{j}=D_{\mathrm{KL}}+\gamma D_{\mathrm{mag}}$, where $\gamma\geq0$ controls the contribution of magnitude differences. The deviation is mapped to a behavioral score as $s_{i,m}^{j}=\exp(-\eta D_{i,m}^{j})$, where $\eta>0$ controls score sensitivity. Since both divergence terms are nonnegative, the resulting score lies in $(0,1]$, with higher values indicating closer alignment with the safe reference. The magnitude weight is fixed at $\gamma=0.1$ to retain KL divergence as the primary deviation measure, while $\eta$ is selected using the validation partition. This score quantifies behavioral deviation from the reference and is not interpreted as a calibrated crash probability. Each SO receives the score of its best-matching neuron (BMU). Specifically, for SO $k$ observed by OV $i$ during window $m$, its behavioral score is $s_{k,i}^{m}=s_{i,m}^{b}$, where $b$ denotes the neuron to which the SO's feature vector is assigned.

\noindent \paragraph{Safe-reference initialization and adaptation}
Although SOM pattern discovery is unsupervised, a safe-driving reference is required to interpret behavioral deviations. The initial reference is computed using ground-truth safe-driving feature vectors from the training partition:
\begin{equation}
    \mathbf{p}_{i}^{\mathrm{ref},0}
    =
    \frac{1}{N_{\mathrm{safe}}}
    \sum_{n=1}^{N_{\mathrm{safe}}}
    \mathbf{x}_{n}^{\mathrm{safe}}.
    \label{eq:reference_initial}
\end{equation}
Thus, safe-driving labels provide the initial reference for score interpretation,
whereas SOM training and prototype formation remain unsupervised and do not
assign predefined risk categories to individual prototypes. To accommodate gradual behavioral changes while limiting the influence of observations that deviate from the trend, the reference is updated using occupied prototypes whose scores exceed the threshold $\tau$. The eligible set in window $m$ is $\mathcal{Q}_{i,m}=\{j:n_{i,m}^{j}>0,\;s_{i,m}^{j}>\tau\}$. Their occupancy-weighted mean is
\begin{equation}
    \mathbf{r}_{i,m}
    =
    \frac{
    \sum_{j\in\mathcal{Q}_{i,m}}
    n_{i,m}^{j}\mathbf{p}_{i,m}^{j}
    }{
    \sum_{j\in\mathcal{Q}_{i,m}}
    n_{i,m}^{j}
    }.
    \label{eq:reference_mean}
\end{equation}
Occupancy weighting gives greater influence to prototypes supported by more observations. To mitigate cumulative drift, the candidate reference is regularized toward the initial safe reference:
\begin{equation}
    \mathbf{r}_{i,m}^{\mathrm{cand}}
    =
    (1-\omega)\mathbf{p}_{i}^{\mathrm{ref},0}
    +\omega\mathbf{r}_{i,m},
    \qquad 0\leq\omega\leq1.
    \label{eq:anchored_reference}
\end{equation}
The reference is then updated using an exponential moving average:
\begin{equation}
    \mathbf{p}_{i}^{\mathrm{ref},m}
    =
    (1-\mu)\mathbf{p}_{i}^{\mathrm{ref},m-1}
    +\mu\mathbf{r}_{i,m}^{\mathrm{cand}},
    \qquad 0<\mu\leq1.
    \label{eq:reference_ema}
\end{equation}
The initial reference acts as an anchor, while $\tau$, $\omega$, and $\mu$ control prototype eligibility, adaptation toward observed patterns, and the update rate, respectively. If no prototype satisfies the selection criterion, the reference remains unchanged. This conservative update limits abrupt shifts and reduces the influence of persistently deviating observations while allowing gradual adaptation. The threshold $\tau=0.70$ is empirically fixed to balance reference adaptation and stability; it governs safe-reference adaptation and does not directly determine an SO's behavioral score. The sensitivity of the scoring mechanism to $\eta$ is evaluated separately, as $\eta$ controls the mapping from deviation to score.

\noindent \paragraph{Handling unoccupied SOM neurons}
The SOM has a fixed set of neurons, but not all are occupied in every observation window. A prototype is computed only for a neuron receiving one or more feature vectors during that window. Unoccupied neurons are excluded from prototype aggregation and reference updates; they are neither assigned artificial feature vectors nor treated as unsafe observations. Each valid SO feature vector is mapped to its BMU using the fixed SOM weights and receives the score of the corresponding occupied prototype. This preserves a consistent pattern representation without requiring every neuron to be populated in each window.

\subsection{Cloud Aggregation and Rating}
\label{sec:aggregation}

At the end of each observation window, an OV transmits the SO identifier, behavioral score, observation timestamps, and monitoring duration to the cloud. To avoid inflating monitoring time due to overlapping windows, the cloud consolidates reports according to their temporal coverage. Let
$\mathcal{I}_{k,i}^{(t)}=\{I_{k,i,m}^{(t)}\}_m$
denote the observation intervals reported by observer $i$ for SO $k$ during aggregation period $t$, where
$I_{k,i,m}^{(t)}=[a_{k,i,m}^{(t)},b_{k,i,m}^{(t)}]$
is clipped to the period boundaries. The total monitoring duration is defined as the length of the union of these intervals:

\[
\mathcal{M}_{k,i}^{(t)}
=
\left|
\bigcup_m I_{k,i,m}^{(t)}
\right|.
\]

The cloud processes the intervals chronologically and assigns each report only the duration not covered by earlier intervals:

\[
\begin{aligned}
\widetilde{\mathcal{M}}_{k,i,m}^{(t)}
=
\left|
I_{k,i,m}^{(t)}
\setminus
\bigcup_{r<m}I_{k,i,r}^{(t)}
\right|,  \hspace{2em}
s_{k,i}^{(t)}
=
\frac{
\sum_m
\widetilde{\mathcal{M}}_{k,i,m}^{(t)}
s_{k,i,m}^{(t)}
}{
\mathcal{M}_{k,i}^{(t)}
}.
\end{aligned}
\]

Here, $s_{k,i,m}^{(t)}$ denotes the score assigned to window $m$. Identical or fully overlapping reports contribute no additional monitoring duration, resulting in a single observer-level assessment for each SO and aggregation period. Monitoring begins when an SO enters the OV's sensing range and ends when it leaves. Re-entry initiates a new interval, while time spent outside the sensing range is excluded. Intervals crossing period boundaries are clipped accordingly, ensuring that monitoring duration reflects the actual in-range observation time. The cloud assigns each observer-level assessment a weight based on monitoring duration, peer consistency, and spatial proximity:

\[
\begin{aligned}
W_{k,i}^{(t)}
=
\mathcal{M}_{k,i}^{(t)}
\kappa_i^{(t)}
P_{k,i}^{(t)},  \hspace{2em}
P_{k,i}^{(t)}
=
\frac{1}{1+\bar d_{k,i}^{(t)}/d_0}.
\end{aligned}
\]

Here, $\kappa_i^{(t)}\in(0,1]$ denotes observer $i$'s consistency-based credibility at the beginning of period $t$, $\bar d_{k,i}^{(t)}$ is its mean distance from SO $k$ over the uniquely covered in-range intervals, and $d_0$ is a reference distance. These factors jointly determine the contribution of each observer to the cloud aggregation.

\paragraph{Observer consistency}
Credibility captures the consistency of an observer's assessments with those of other observers evaluating the same SO; it does not represent verified accuracy. For each jointly observed SO, the cloud computes a leave-one-observer-out weighted consensus:

\[
\tilde{s}_{k,-i}^{(t)}
=
\frac{
\sum_{i'\neq i}W_{k,i'}^{(t)}s_{k,i'}^{(t)}
}{
\sum_{i'\neq i}W_{k,i'}^{(t)}
}.
\]

The disagreement of observer $i$ with this consensus is defined as

\[
e_{k,i}^{(t)}
=
\left|
s_{k,i}^{(t)}-\tilde{s}_{k,-i}^{(t)}
\right|.
\]

Let $\mathcal{K}_i^{(t)}$ denote the set of SOs jointly assessed by observer $i$ and at least one other observer. The mean disagreement is then

\[
\bar{e}_i^{(t)}
=
\frac{1}{|\mathcal{K}_i^{(t)}|}
\sum_{k\in\mathcal{K}_i^{(t)}}e_{k,i}^{(t)}.
\]

Credibility is updated according to

\[
\kappa_i^{(t+1)}
=
(1-\xi)\kappa_i^{(t)}
+
\xi\exp(-\bar{e}_i^{(t)}),
\]

where $\xi\in(0,1]$ controls the update rate. Credibility is initialized to $\kappa_0\in(0,1]$. All reports in period $t$ use the credibility available at the beginning of that period, and the update is performed after aggregation. If no valid peer consensus is available, the observer's previous credibility is retained.

\paragraph{Aggregation and persistent rating}
The cloud computes the period-level score for SO $k$ as the weighted mean of valid observer-level assessments:

\[
\mathrm{AggScore}_k^{(t)}
=
\frac{
\sum_i W_{k,i}^{(t)}s_{k,i}^{(t)}
}{
\sum_i W_{k,i}^{(t)}
}.
\]

Only reports with valid positive weights are included. The persistent rating is updated using an exponential moving average:

\[
\begin{aligned}
\mathrm{Rating}_k^{(t)}
=
\lambda\mathrm{AggScore}_k^{(t)}
+
(1-\lambda)\mathrm{Rating}_k^{(t-1)},  \hspace{2em}
\qquad \lambda\in(0,1].
\end{aligned}
\]

The parameter $\lambda$ controls the influence of the latest aggregate relative to the rating history. A newly observed SO is initialized with its first valid aggregate score. If no valid reports are received, or the aggregate cannot be computed from positive weights, the previous rating is retained. Similarly, credibility remains unchanged when sufficient peer evidence is unavailable. Thus, missing observations do not themselves imply behavioral improvement or deterioration.

\paragraph{Computational Complexity}

The online computational complexity of \textit{PeerLens} is primarily determined by SOM-based pattern matching and KL-divergence computation. For each feature vector $\mathbf{x}^{T_{i,m}}$, identifying its best-matching unit (BMU) among the $p \times q$ SOM neurons requires $O(pq)$ distance computations. The subsequent KL-divergence calculation has a complexity of $O(d)$, where $d$ is the feature dimension. Since the number of behavioral features is fixed ($d=5$), this computation incurs constant overhead. Therefore, the complexity of scoring a single observation is $O(pq)+O(d)=O(pq)$. Since the SOM dimensions are fixed after offline training, the inference cost is independent of the training dataset size. Furthermore, score aggregation and EMA-based rating updates introduce relatively small computational overhead. Overall, these characteristics indicate that \textit{PeerLens} has manageable computational requirements for vehicle-level behavioral assessment in intelligent transportation systems.

\section{Evaluation}
\label{sec:evaluation}

\subsection{Datasets and Annotation}

PeerLens evaluates vehicle interactions using FHWA's NGSIM US-101~\cite{coifman2017critical}, WUT-NGSIM~\cite{hmsb-ka76-22}, and the modified Waymo Open Dataset described in~\cite{hu2022processing}. Together, these datasets represent freeway, urban, and mixed-traffic environments. The processing and construction of the modified Waymo dataset are documented in the cited study. As these datasets lack behavioral risk annotations, we manually annotated the observed driving behavior using the available video footage. Three independent annotators assigned a risk label to each data row, classifying the observed behavior into one of three levels: Low, Moderate, or High. Each row served as an annotation unit, and the label was assigned based on the observed driving behavior in the corresponding temporal segment, regardless of the observer's perspective. Inter-annotator agreement, measured using Fleiss' $\kappa$, was 0.74, 0.81, and 0.78 for NGSIM US-101, WUT-NGSIM, and the modified Waymo dataset, respectively. Disagreements were reviewed jointly, and the final ground-truth label for each row was determined by majority vote. For evaluation, the ground-truth risk label of each temporal window was derived by majority voting over the row-level labels within that window. PeerLens generated a risk score for each successive window, which was evaluated against the corresponding window-level ground-truth label. All measurements were converted to SI units, and trucks and motorcycles were excluded. Data were partitioned by recording sequence into training, validation, and test sets using a 70:15:15 ratio to prevent overlap between sequences.

\subsection{Implementation}
\label{exp:setup}

\begin{figure}[t]
    \centering

    \begin{subfigure}[b]{0.44\linewidth}
        \centering
        \includegraphics[width=\linewidth]{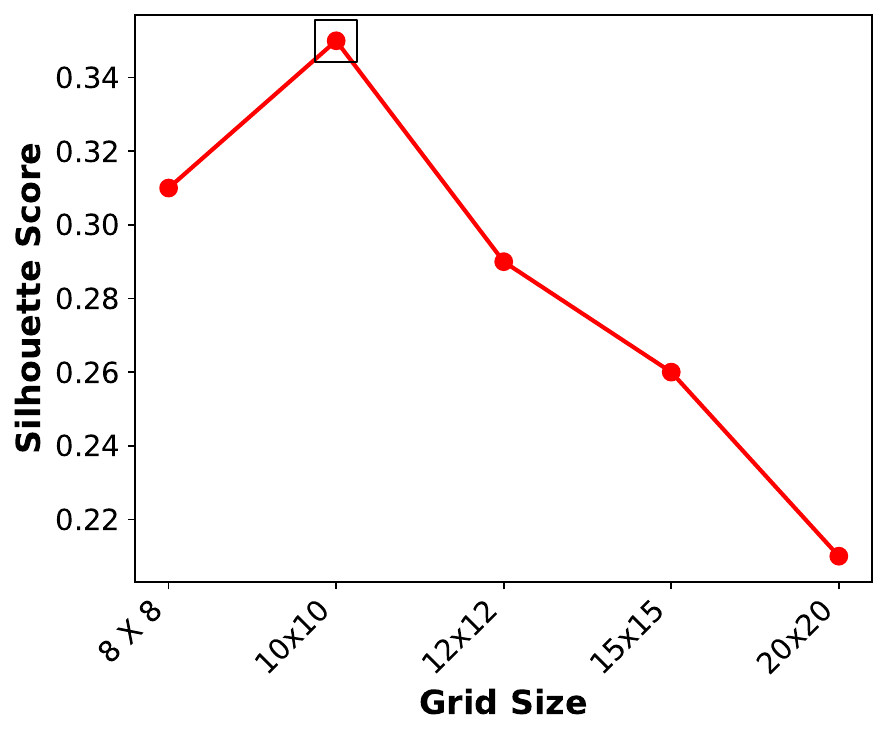}
        \caption{}
        \label{fig:silhouette_score}
    \end{subfigure}
    \begin{subfigure}[b]{0.42\linewidth}
        \centering
        \includegraphics[width=\linewidth]{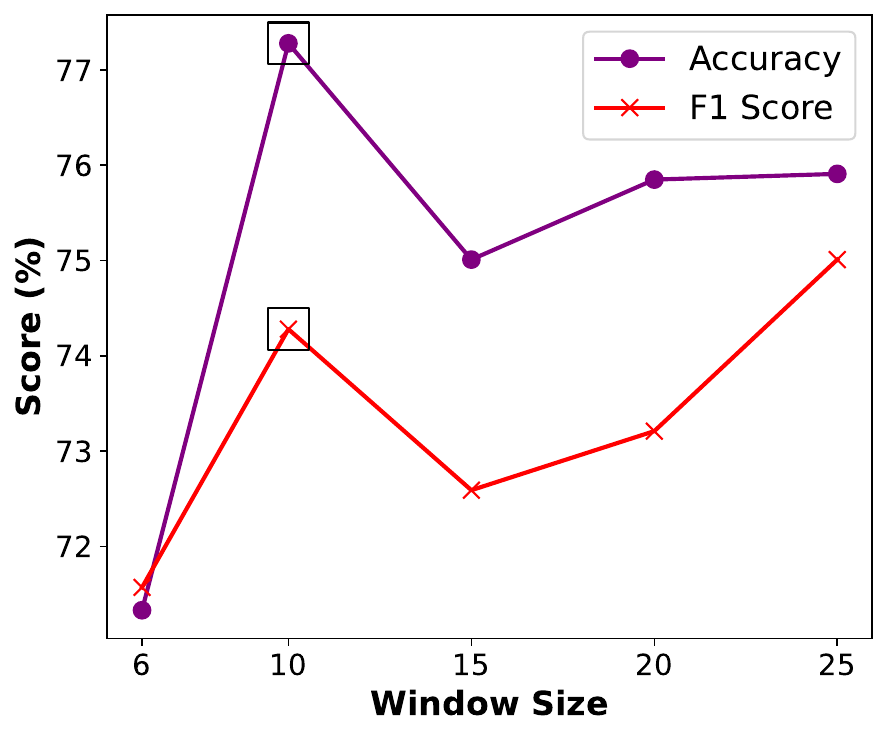}
        \caption{}
        \label{fig:window_size_ablation}
    \end{subfigure}

    \caption{(a) Silhouette score for different SOM grid sizes. (b) Effect of fixed window size on classification performance, with 10 s selected as the initial window size for the adaptive-window configuration.}
    \label{fig:hyperparameter_analysis}
\end{figure}

\paragraph{Observation and Feature Configuration}PeerLens uses an initial observation window of 10~s, selected through the window-length ablation (Figure~\ref{fig:window_size_ablation}), and a sensing range of 150~m. Since the datasets lack explicit OV perspectives, relative speed, acceleration, and lateral position are computed for each vehicle acting as the OV, thereby emulating observer-relative measurements. Lane identifiers and space headway are used to derive the LCR and SHE, respectively, without requiring relative measurements. These reconstructed perspectives rely on ground-truth trajectories and do not account for radar measurement noise or occlusion, representing idealized observer-relative measurements.

\paragraph{Observation Adaptation and Feature Scaling}
Observation duration adapts to congestion within empirically determined bounds of 6--30~s, using exponential smoothing and bounded relative updates to limit transient fluctuations. The congestion-adaptation parameters are set to $\alpha=0.3$, $\delta_{\max}=0.2$, and $v_{\min}=1.0$~m/s. The stabilization constant $C_0$ is defined as the 5th percentile of positive congestion-index values. The congestion sensitivity parameter is set to $\beta=0.1$, while the score-sensitivity parameter is set to $\eta=2$, based on sensitivity analysis. Features are min-max scaled using training-set statistics, which are applied unchanged to validation and test data. The scaled vectors serve as SOM inputs, while probability normalization is used only for KL-divergence computation (Section~4.4).

\paragraph{SOM Configuration and Safe Reference}
The SOM is trained on pooled training vectors using a $10\times10$ grid selected through silhouette analysis (Figure~\ref{fig:silhouette_score}), 50 iterations, and a learning rate of 0.01. The neighborhood radius is initialized to 5 and linearly decays to 1 over the training iterations. Its weights remain fixed after training, and each occupied neuron is represented by its mean feature vector. The safe reference is initialized from safe-driving training instances and updated using eligible prototypes, with occupancy weighting, an anchoring coefficient $\omega=0.2$, and an EMA rate of $\mu=0.1$. Prototype eligibility is controlled by $\tau=0.70$, while the magnitude weight is $\gamma=0.1$, retaining KL divergence as the primary deviation measure. A numerical stability constant of $\epsilon=10^{-8}$ is used in KL-divergence computation. The deviation is mapped to scores using $\eta=2$, and each SO receives the score of its best-matching neuron.

\paragraph{Scoring and Observer Aggregation} Observer ratings are aggregated using an EMA with $\lambda=0.7$. The cloud aggregation window is 30~s. Observer credibility is initialized to $\kappa_0=1.0$ and updated at a rate of $\xi=0.2$. Spatial weighting uses a reference distance of $d_0=50$~m. Score-to-risk classification thresholds are selected using validation data. The initial observation window and SOM grid are determined through the reported ablation and silhouette analyses, respectively. Parameters not selected through these analyses are configured based on design considerations and preliminary experimentation rather than independently optimized. Model training and safe-reference initialization use training data, and the final configuration is fixed before test evaluation.

\begin{figure}
    \centering
    \includegraphics[width=0.7\linewidth]{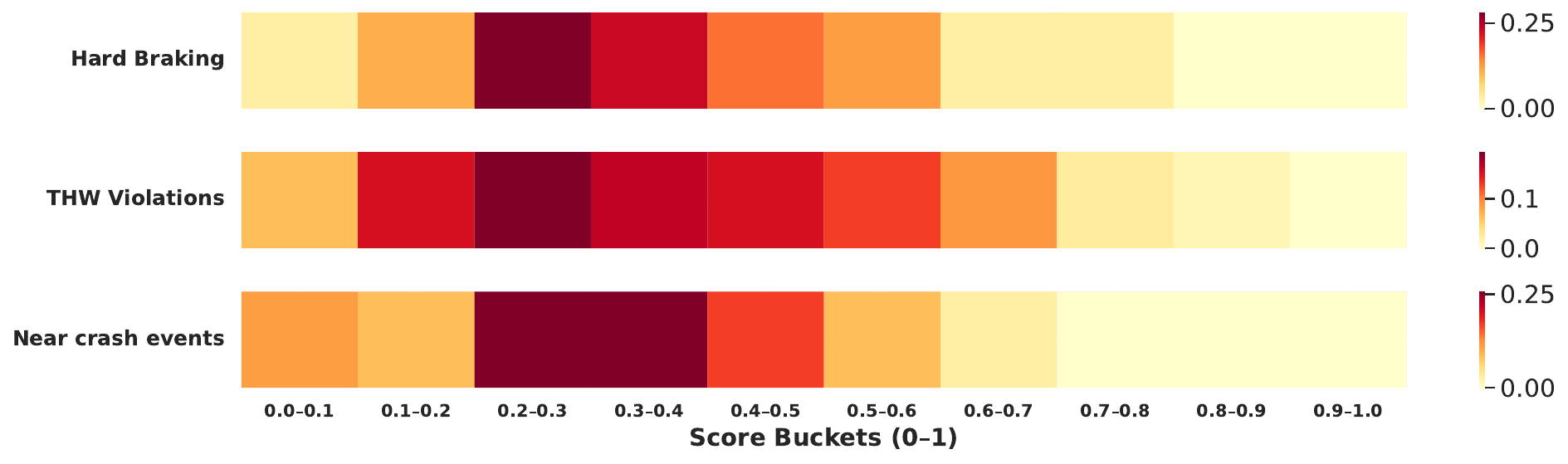}
    \caption{Alignment between PeerLens and established safety indicators (hard braking, THW, and near-crash events).}
    \label{fig:heatmap}
\end{figure}

\begin{figure}[!t]
    \centering
    \includegraphics[width=0.55\linewidth]{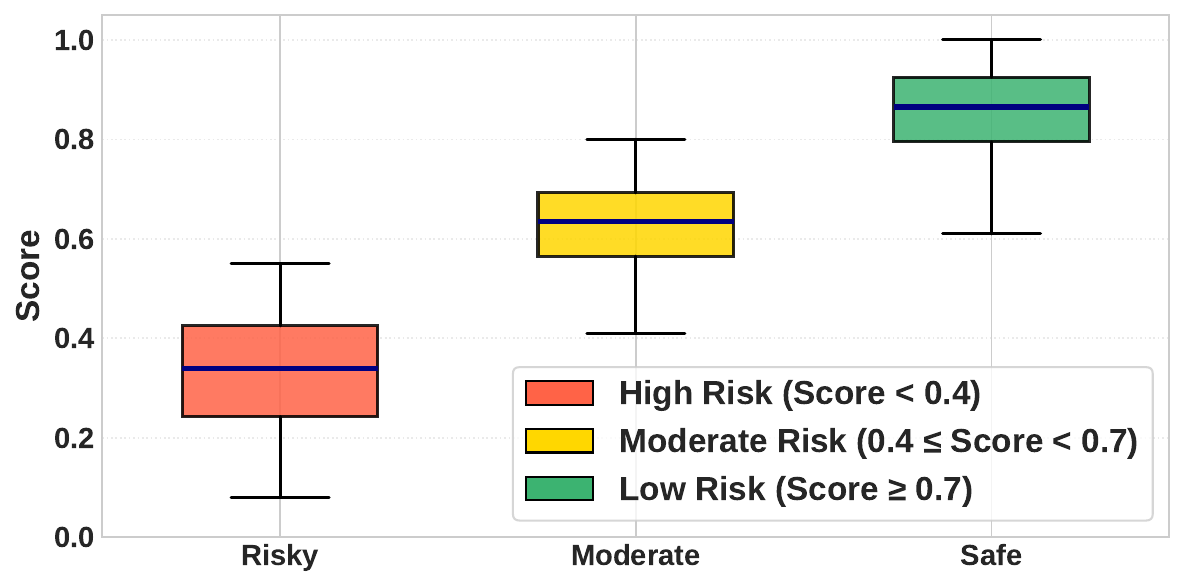}
    \caption{Distribution of PeerLens across ground-truth risk categories.}
    \label{fig:distribution}
\end{figure}

\section{Experiments and Results}\label{sec:results}

\subsection{Behavioral Score Validation}\label{exp:score_to_risk}

We first examine whether PeerLens scores reflect variations in driving safety by analyzing their association with established safety indicators and manually annotated risk categories.

\paragraph{Alignment with Safety Indicators}

We evaluate the association between PeerLens scores and three surrogate safety indicators: hard braking, time headway (THW), and near-crash events. Hard braking events are identified when longitudinal acceleration falls below $-5.0\,\mathrm{m/s^2}$~\cite{durrani2021predicting}. THW violations occur when $\mathrm{THW}<1.5\,\mathrm{s}$~\cite{ramezani2020comparing}, while near-crash events are identified when $\mathrm{\text{time to collision} (TTC)}<3.0\,\mathrm{s}$~\cite{ramezani2020comparing,li2011safety}. Observations were grouped into ten equal-width score intervals spanning $(0,1]$, and the proportion of observations exhibiting each safety indicator within each interval was computed. Figure~\ref{fig:heatmap} shows that these safety-related events are more prevalent in lower-score intervals, with particularly pronounced occurrence in the 0.2--0.4 range, whereas their prevalence generally decreases across higher-score intervals. This pattern suggests an association between lower PeerLens scores and a greater prevalence of safety-related deviations, supporting the relevance of the behavioral scores to established surrogate safety indicators.

\paragraph{Score-to-Risk Mapping}

Figure~\ref{fig:distribution} illustrates the distribution of PeerLens scores across the manually annotated risk categories, showing a general correspondence between low-, moderate-, and high-risk behaviors and higher, intermediate, and lower scores, respectively. To enable classification-based evaluation, the continuous behavioral scores were mapped to the three risk categories using thresholds of 0.4 and 0.7, selected by maximizing macro-F1 against the manually annotated risk categories on the validation set. Accordingly, scores below 0.4 were classified as \textit{High Risk}, scores between 0.4 and 0.7 as \textit{Moderate Risk}, and scores of 0.7 or higher as \textit{Low Risk}. These thresholds were fixed prior to evaluation on the held-out test set.

\begin{table*}[!ht]
\centering
\caption{Performance comparison of PeerLens against existing driving behavior scoring methods across the evaluated datasets. Results are reported as mean and standard deviation across five runs.}
\resizebox{1\linewidth}{!}{
\begin{tabular}{lcccccc}
\toprule
\multirow{2}{*}{\textbf{Method}} 
& \multicolumn{2}{c}{\textbf{NGSIM}} 
& \multicolumn{2}{c}{\textbf{WUT-NGSIM}} 
& \multicolumn{2}{c}{\textbf{Modified Waymo}} \\

\cline{2-7}

& \textbf{Accuracy (\%)} & \textbf{F1-score (\%)} 
& \textbf{Accuracy (\%)} & \textbf{F1-score (\%)} 
& \textbf{Accuracy (\%)} & \textbf{F1-score (\%)} \\
\midrule

Scotto \cite{8746461}          
& $74.5 \pm 1.24$ & $72.9 \pm 2.26$ 
& $74.2 \pm 2.23$ & $73.8 \pm 2.25$ 
& $75.6 \pm 3.27$ & $74.9 \pm 2.28$ \\

GP Risk Scoring \cite{8410904} 
& $77.3 \pm 1.22$ & $76.9 \pm 3.23$ 
& $76.1 \pm 3.21$ & $75.4 \pm 2.22$ 
& $76.4 \pm 2.24$ & $75.8 \pm 2.25$ \\

Driver Black Box \cite{yuksel2021driver} 
& $79.7 \pm 3.25$ & $78.4 \pm 2.24$ 
& $78.4 \pm 3.23$ & $77.9 \pm 2.22$ 
& $79.2 \pm 2.24$ & $79.6 \pm 4.23$ \\

PTARL \cite{10.1145/3219819.3219985} 
& $81.9 \pm 3.21$ & $80.1 \pm 4.24$ 
& $80.8 \pm 4.22$ & $80.3 \pm 2.23$ 
& $80.5 \pm 1.23$ & $80.4 \pm 2.24$ \\

Seo et al. \cite{seo2022driving} 
& $79.34 \pm 3.28$ & $78.62 \pm 2.25$ 
& $80.12 \pm 4.27$ & $79.31 \pm 1.26$ 
& $78.95 \pm 2.29$ & $77.84 \pm 1.28$ \\

Guo et al. \cite{guo2025assessing} 
& $76.14 \pm 2.34$ & $75.92 \pm 1.15$ 
& $75.22 \pm 2.33$ & $74.31 \pm 3.63$ 
& $75.55 \pm 2.19$ & $75.44 \pm 3.18$ \\

\rowcolor{blue!20}
\textbf{PeerLens (Proposed)}      
& $\mathbf{83.15 \pm 2.19}$ & $\mathbf{84.45 \pm 2.18}$ 
& $\mathbf{85.31 \pm 2.17}$ & $\mathbf{84.28 \pm 1.19}$ 
& $\mathbf{84.67 \pm 1.18}$ & $\mathbf{82.11 \pm 2.20}$ \\
\bottomrule
\end{tabular}
}
\label{tab:metrics_comparison}
\end{table*}

\begin{figure}[!t]
    \centering
    \includegraphics[width=0.7\linewidth]{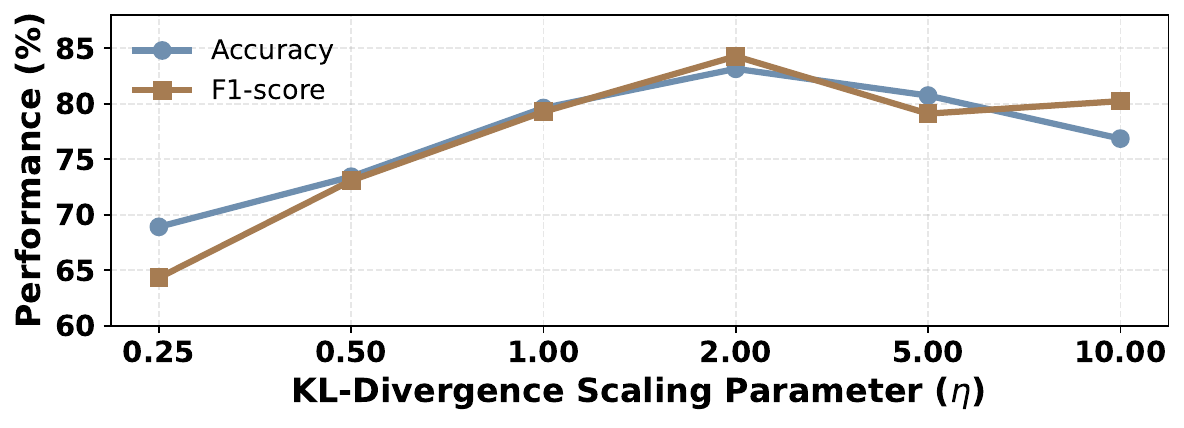}
    \caption{Sensitivity analysis of the KL-divergence scaling parameter $\eta$.}
    \label{fig:eta_sensitivity}
\end{figure}

\begin{table*}[t]
    \centering
    \caption{Ablation study of PeerLens across three datasets. Results are reported as mean $\pm$ standard deviation.}
    \label{tab:peerlens_ablation}
    \small
    \setlength{\tabcolsep}{4pt}
    \resizebox{\textwidth}{!}{%
    \begin{tabular}{l cc cc cc}
        \toprule
        & \multicolumn{2}{c}{\textbf{NGSIM}}
        & \multicolumn{2}{c}{\textbf{WUT-NGSIM}}
        & \multicolumn{2}{c}{\textbf{Modified Waymo}} \\
        \cmidrule(lr){2-3}
        \cmidrule(lr){4-5}
        \cmidrule(lr){6-7}
        \textbf{Configuration}
        & Acc. & F1
        & Acc. & F1
        & Acc. & F1 \\
        \midrule

        Direct feature-level KL
        & 76.32 $\pm$ 1.63 & 76.11 $\pm$ 2.48
        & 79.64 $\pm$ 1.99 & 77.88 $\pm$ 2.43
        & 79.30 $\pm$ 2.66 & 79.81 $\pm$ 3.68 \\

        SOM-based KL
        & 82.10 $\pm$ 2.7 & 83.00 $\pm$ 1.9
        & 84.00 $\pm$ 1.55 & 83.10 $\pm$ 2.68
        & 83.30 $\pm$ 3.33 & 81.00 $\pm$ 2.01 \\

        \midrule

        KL divergence only
        & 80.30 $\pm$ 2.11 & 81.20 $\pm$ 1.68
        & 81.30 $\pm$ 2.48 & 81.40 $\pm$ 2.67
        & 80.50 $\pm$ 2.36 & 79.20 $\pm$ 1.95 \\

        KL divergence + magnitude
        & 82.70 $\pm$ 2.97 & 83.70 $\pm$ 2.38
        & 84.70 $\pm$ 2.55 & 83.80 $\pm$ 2.43
        & 83.90 $\pm$ 3.01 & 81.60 $\pm$ 2.5 \\

        \midrule

        Fixed safe reference
        & 82.50 $\pm$ 1.09 & 83.50 $\pm$ 1.88
        & 84.50 $\pm$ 2.63 & 83.60 $\pm$ 2.47
        & 83.70 $\pm$ 2.87 & 81.40 $\pm$ 2.51 \\

        Adaptive safe reference
        & 82.90 $\pm$ 1.03 & 84.00 $\pm$ 1.69
        & 85.00 $\pm$ 2.95 & 84.00 $\pm$ 3.04
        & 84.20 $\pm$ 2.95 & 81.80 $\pm$ 2.83 \\

        \midrule

   \textbf{Full PeerLens}
& \textbf{83.15 $\pm$ 2.19} & \textbf{84.45 $\pm$ 2.18}
& \textbf{85.31 $\pm$ 2.17} & \textbf{84.28 $\pm$ 1.19}
& \textbf{84.67 $\pm$ 1.18} & \textbf{82.11 $\pm$ 2.20} \\

        \bottomrule
    \end{tabular}%
    }
    \vspace{2pt}

    \footnotesize
    Acc. denotes accuracy (\%), and F1 denotes macro-F1 (\%).
    Values are reported as mean $\pm$ standard deviation across repeated runs.
\end{table*}

\subsection{Performance Evaluation}
\label{exp:scoring_evaluation}

We compare PeerLens with six driving-behavior assessment methods: Scotto~\cite{8746461}, genetic-programming-based scoring~\cite{8410904}, Driver Black Box~\cite{yuksel2021driver}, PTARL~\cite{10.1145/3219819.3219985}, Guo et al.~\cite{guo2025assessing}, and sparse NMF-based scoring by Seo et al.~\cite{seo2022driving}. Their core scoring or representation mechanisms were reimplemented for the observer-observee (OV-SO) task using the same trajectory-derived observation sequences, three-level risk annotations, and train, validation, and test partitions. Baseline configurations were selected using validation data, and all method outputs were aligned so that lower scores correspond to higher risk. Risk thresholds were tuned independently for each method on the validation set. For each baseline that produces continuous scores, two thresholds were selected on the validation set to map scores to High, Moderate, and Low Risk categories, using macro-F1 as the optimization criterion. The thresholds were then fixed and applied to the test set without further adjustment. Thus, all methods use the same data partitions and validation-based calibration protocol, without imposing PeerLens-specific thresholds on competing methods. Each method was evaluated over five runs using different random seeds and fixed data partitions. Table~\ref{tab:metrics_comparison} reports the mean and standard deviation of accuracy and macro-F1 across runs. PeerLens achieves the highest accuracy and F1 score across all three datasets. Compared with the strongest baseline, it improves accuracy by 1.25, 4.51, and 4.17 percentage points on NGSIM, WUT-NGSIM, and Modified Waymo, respectively. The corresponding F1-score improvements are 4.35, 3.98, and 1.71 percentage points. PTARL achieves the highest baseline F1-score across all three datasets.

\paragraph{Sensitivity Analysis of $\eta$}

We investigated the sensitivity of the scoring function to the KL-divergence scaling parameter $\eta$ by varying it over $\{0.25,0.5,1,2,5,10\}$ while keeping the remaining parameters fixed. As $\eta$ controls the sensitivity of behavioral scores to deviations from the safe-behavior reference, its value influences the separation between behavioral patterns. Figure~\ref{fig:eta_sensitivity} shows that performance improves with increasing $\eta$ up to 2, beyond which it declines. The highest accuracy and F1-score are achieved at $\eta=2$, which is therefore adopted in the subsequent experiments.

\paragraph{Ablation Study}

To assess the contribution of individual design components, we conduct an ablation study across NGSIM, WUT-NGSIM, and Modified Waymo, varying three design choices while keeping the remaining components and evaluation protocol unchanged. Table~\ref{tab:peerlens_ablation} reports the mean and standard deviation of accuracy and macro-F1. First, Direct feature-level KL computes divergence directly between the observed feature vector and safe-reference features, without mapping observations to SOM prototypes. In contrast, SOM-based KL computes divergence using the SOM-derived prototype representation, thereby preserving the proposed behavioral abstraction. Direct feature-level KL yields lower mean performance than SOM-based KL on all three datasets. On NGSIM, accuracy and macro-F1 decrease from 82.10\% to 76.32\% and from 83.00\% to 76.11\%, respectively. The difference is smaller for Modified Waymo macro-F1, where the scores are 79.81\% and 81.00\%, respectively, and should be interpreted in light of the reported variability. Second, KL divergence only uses KL divergence as the sole deviation measure, with the magnitude contribution disabled. KL divergence + magnitude combines KL divergence with the magnitude of behavioral deviation, as in the proposed formulation. This addition improves the mean accuracy and macro-F1 by 2.4 and 2.5 percentage points, respectively, on NGSIM, with similar mean improvements on WUT-NGSIM and Modified Waymo. Third, Fixed safe reference uses the initially constructed safe-driving reference and disables subsequent reference updates, whereas Adaptive safe reference retains the update mechanism and evolves the reference using eligible observations. Adaptive updating yields small mean gains across the datasets. On NGSIM, accuracy increases from 82.50\% to 82.90\%, and macro-F1 increases from 83.50\% to 84.00\%. However, these gains are modest relative to the reported standard deviations; therefore, the results do not establish a consistent or statistically significant improvement from adaptive updating. Overall, the ablation results support the contribution of SOM-based behavioral representation and magnitude-aware deviation scoring. The adaptive safe-reference mechanism provides modest improvements in mean performance, but its benefit should be interpreted cautiously given the observed variability.

\begin{table*}[!t]
\centering
\caption{Clean and corrupted accuracy under 20\% observer-report
corruption across three datasets. Clean accuracy is reported once
per scorer. Drop denotes the reduction in accuracy, in percentage
points.}
\label{tab:robust_scorers}

\resizebox{\textwidth}{!}{%
\begin{tabular}{l|c|cc|cc|cc}
\toprule
& \textbf{Clean}
& \multicolumn{2}{c|}{\textbf{Single observer}}
& \multicolumn{2}{c|}{\textbf{Median aggregation}}
& \multicolumn{2}{c}{\textbf{PeerLens aggregation}} \\
\textbf{Scorer}
& Accuracy
& Corrupted & Drop
& Corrupted & Drop
& Corrupted & Drop \\
\midrule

\multicolumn{8}{l}{\textit{NGSIM}} \\

Scotto \cite{8746461}
& 74.50
& 67.01 & 7.49
& 70.30 & 4.20
& 73.00 & 1.50 \\

GP Risk Scoring \cite{8410904}
& 77.30
& 70.25 & 7.05
& 73.50 & 3.80
& 75.90 & 1.40 \\

Driver Black Box \cite{yuksel2021driver}
& 79.70
& 72.89 & 6.81
& 76.20 & 3.50
& 78.40 & 1.30 \\

PTARL \cite{10.1145/3219819.3219985}
& 81.90
& 75.93 & 5.97
& 78.70 & 3.20
& 80.70 & 1.20 \\

Seo et al. \cite{seo2022driving}
& 79.34
& 72.13 & 7.21
& 75.44 & 3.90
& 77.94 & 1.40 \\

Guo et al. \cite{guo2025assessing}
& 76.14
& 70.42 & 5.72
& 72.84 & 3.30
& 74.94 & 1.20 \\

\rowcolor{blue!10}
\textbf{PeerLens (SOM--KL)}
& 83.15
& 77.65 & \textbf{5.50}
& 79.45 & \textbf{3.70}
& 82.75 & \textbf{0.40} \\

\midrule
\multicolumn{8}{l}{\textit{WUT-NGSIM}} \\

Scotto \cite{8746461}
& 74.20
& 66.44 & 7.76
& 70.10 & 4.10
& 72.80 & 1.40 \\

GP Risk Scoring \cite{8410904}
& 76.10
& 69.88 & 6.22
& 72.60 & 3.50
& 74.80 & 1.30 \\

Driver Black Box \cite{yuksel2021driver}
& 78.40
& 73.93 & 4.47
& 75.60 & 2.80
& 77.20 & 1.20 \\

PTARL \cite{10.1145/3219819.3219985}
& 80.80
& 77.15 & 3.65
& 78.30 & 2.50
& 79.70 & 1.10 \\

Seo et al. \cite{seo2022driving}
& 80.12
& 73.56 & 6.56
& 76.42 & 3.70
& 78.82 & 1.30 \\

Guo et al. \cite{guo2025assessing}
& 75.22
& 70.17 & 5.05
& 72.22 & 3.00
& 74.12 & 1.10 \\

\rowcolor{blue!10}
\textbf{PeerLens (SOM--KL)}
& 85.31
& 80.51 & \textbf{4.80}
& 82.76 & \textbf{2.55}
& 85.01 & \textbf{0.30} \\

\midrule
\multicolumn{8}{l}{\textit{Modified Waymo}} \\

Scotto \cite{8746461}
& 75.60
& 66.85 & 8.75
& 71.10 & 4.50
& 74.00 & 1.60 \\

GP Risk Scoring \cite{8410904}
& 76.40
& 70.02 & 6.38
& 72.80 & 3.60
& 75.00 & 1.40 \\

Driver Black Box \cite{yuksel2021driver}
& 79.20
& 74.58 & 4.62
& 76.30 & 2.90
& 77.90 & 1.30 \\

PTARL \cite{10.1145/3219819.3219985}
& 80.50
& 76.02 & 4.48
& 77.80 & 2.70
& 79.30 & 1.20 \\

Seo et al. \cite{seo2022driving}
& 78.95
& 71.88 & 7.07
& 74.95 & 4.00
& 77.55 & 1.40 \\

Guo et al. \cite{guo2025assessing}
& 75.55
& 70.44 & 5.11
& 72.45 & 3.10
& 74.35 & 1.20 \\

\rowcolor{blue!10}
\textbf{PeerLens (SOM--KL)}
& 84.67
& 79.47 & \textbf{5.20}
& 82.02 & \textbf{2.65}
& 84.27 & \textbf{0.40} \\

\bottomrule
\end{tabular}%
}
\end{table*}

\begin{figure}[t]
    \centering
    \includegraphics[width=\linewidth]{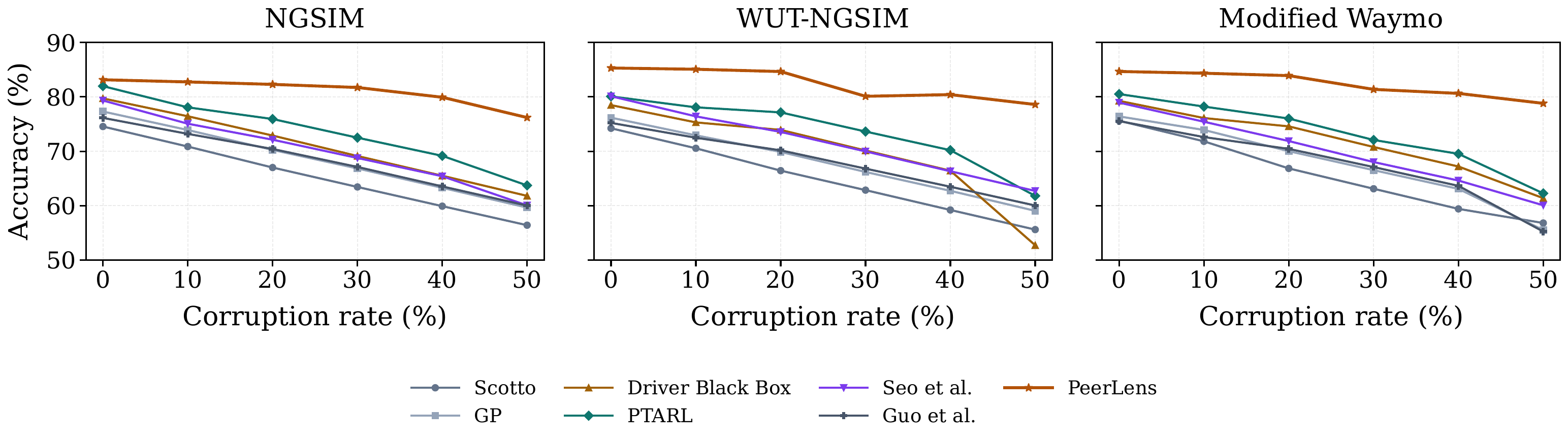}
    \caption{Sensitivity of different scoring methods to increasing corruption rates in observer reports across NGSIM, WUT-NGSIM, and the modified Waymo dataset.}
    \label{fig:corruption_sweep}
\end{figure}

\begin{table*}[t]
\centering
\caption{Ablation study of multi-observer aggregation and weighting
mechanisms in PeerLens. Results are reported as mean $\pm$ standard
deviation across five runs.}
\label{tab:aggregation_ablation}
\resizebox{\textwidth}{!}{%
\begin{tabular}{lcccccc}
\toprule
& \multicolumn{2}{c}{NGSIM}
& \multicolumn{2}{c}{WUT-NGSIM}
& \multicolumn{2}{c}{Modified Waymo} \\
\cmidrule(lr){2-3}
\cmidrule(lr){4-5}
\cmidrule(lr){6-7}
Aggregation Variant
& Accuracy (\%) & Macro-F1 (\%)
& Accuracy (\%) & Macro-F1 (\%)
& Accuracy (\%) & Macro-F1 (\%) \\
\midrule
Single-observer PeerLens
& 76.31 $\pm$ 1.5 & 75.58 $\pm$ 1.8
& 76.03 $\pm$ 1.6 & 76.24 $\pm$ 1.7
& 77.56 $\pm$ 1.4 & 76.81 $\pm$ 1.6 \\

Mean aggregation
& 80.09 $\pm$ 1.4 & 79.40 $\pm$ 1.6
& 79.07 $\pm$ 1.5 & 77.13 $\pm$ 1.5
& 80.24 $\pm$ 1.3 & 79.59 $\pm$ 1.4 \\

Median aggregation
& 80.56 $\pm$ 1.3 & 78.48 $\pm$ 1.5
& 79.55 $\pm$ 1.4 & 78.87 $\pm$ 1.6
& 80.81 $\pm$ 1.2 & 79.22 $\pm$ 1.5 \\

Credibility-only
& 80.30 $\pm$ 1.3 & 81.51 $\pm$ 1.5
& 78.08 $\pm$ 1.4 & 78.25 $\pm$ 1.4
& 80.11 $\pm$ 1.2 & 80.57 $\pm$ 1.3 \\

Proximity-only
& 81.51 $\pm$ 1.4 & 80.80 $\pm$ 1.6
& 82.52 $\pm$ 1.5 & 80.84 $\pm$ 1.5
& 81.86 $\pm$ 1.3 & 80.17 $\pm$ 1.4 \\

Full PeerLens
& 83.15 $\pm$ 2.19 & 84.45 $\pm$ 2.18
& 85.31 $\pm$ 2.17 & 84.28 $\pm$ 1.19
& 84.67 $\pm$ 1.18 & 82.11 $\pm$ 2.2 \\
\bottomrule
\end{tabular}%
}
\end{table*}

\subsection{Robustness of Multi-Observer Behavior Assessment}

\noindent \paragraph{Setup} We evaluate PeerLens through three complementary experiments: robustness to corrupted observer reports, ablation of its aggregation components, and sensitivity to increasing corruption rates. To simulate unreliable observations, a specified fraction of individual reports is randomly selected and corrupted before aggregation. Each selected score is replaced with a random value drawn uniformly from one of the two alternative risk-category ranges. We consider a fixed corruption rate of 20\% for the robustness comparison and vary it from 0\% to 50\% in increments of 10\% for the sensitivity analysis. To ensure a fair comparison, all methods use identical corruption masks and random seeds. Baseline scoring methods are evaluated under three aggregation configurations: (i) single-observer scoring, (ii) median aggregation, and (iii) PeerLens aggregation, which incorporates observation duration, proximity, and observer credibility. The ablation study additionally examines mean aggregation and the individual weighting components. All methods use the same observer-relative features, observation windows, and validation-based threshold-tuning protocol. Results are averaged over five runs.

\noindent\paragraph{Robustness to Corrupted Observer Reports}
Table~\ref{tab:robust_scorers} evaluates the robustness of driving-behavior scoring methods under 20\% observer-report corruption, measured by the reduction in classification accuracy relative to clean observations. Across all three datasets and scoring methods, single-observer scoring incurs the largest degradation, highlighting its sensitivity to errors in individual reports. Median aggregation reduces this degradation by combining observations from multiple observers. PeerLens aggregation further improves robustness, yielding accuracy drops of only 0.40, 0.30, and 0.40 percentage points on NGSIM, WUT-NGSIM, and Modified Waymo, respectively. These results indicate that PeerLens aggregation provides greater resilience to corrupted reports than unweighted median aggregation. For the proposed SOM--KL scorer, degradation decreases progressively from single-observer scoring to median and PeerLens aggregation, demonstrating the benefit of incorporating multiple observer reports and the proposed aggregation strategy under noisy observations.

\noindent\paragraph{Robustness Across Corruption Rates}
Figure~\ref{fig:corruption_sweep} examines the sensitivity of the scoring methods to increasing corruption in observer reports, with the corruption rate varying from 0\% to 50\%. For this experiment, all scoring methods are evaluated using the full PeerLens aggregation procedure. This common aggregation protocol allows us to compare the scoring methods under increasingly unreliable observer reports. The baseline methods exhibit a decline in accuracy as the corruption rate increases, indicating their sensitivity to report corruption. In contrast, PeerLens maintains comparatively high accuracy across all three datasets, decreasing from 83.15\% to 76.20\% on NGSIM, from 85.31\% to 78.60\% on WUT-NGSIM, and from 84.67\% to 78.81\% on the modified Waymo dataset. These changes correspond to absolute decreases of 6.95, 6.71, and 5.86 percentage points, respectively. The results indicate that PeerLens maintains relatively stable performance as the proportion of corrupted
observer reports increases.

\begin{figure}[!t]
    \centering   
    \includegraphics[width=0.7\linewidth]{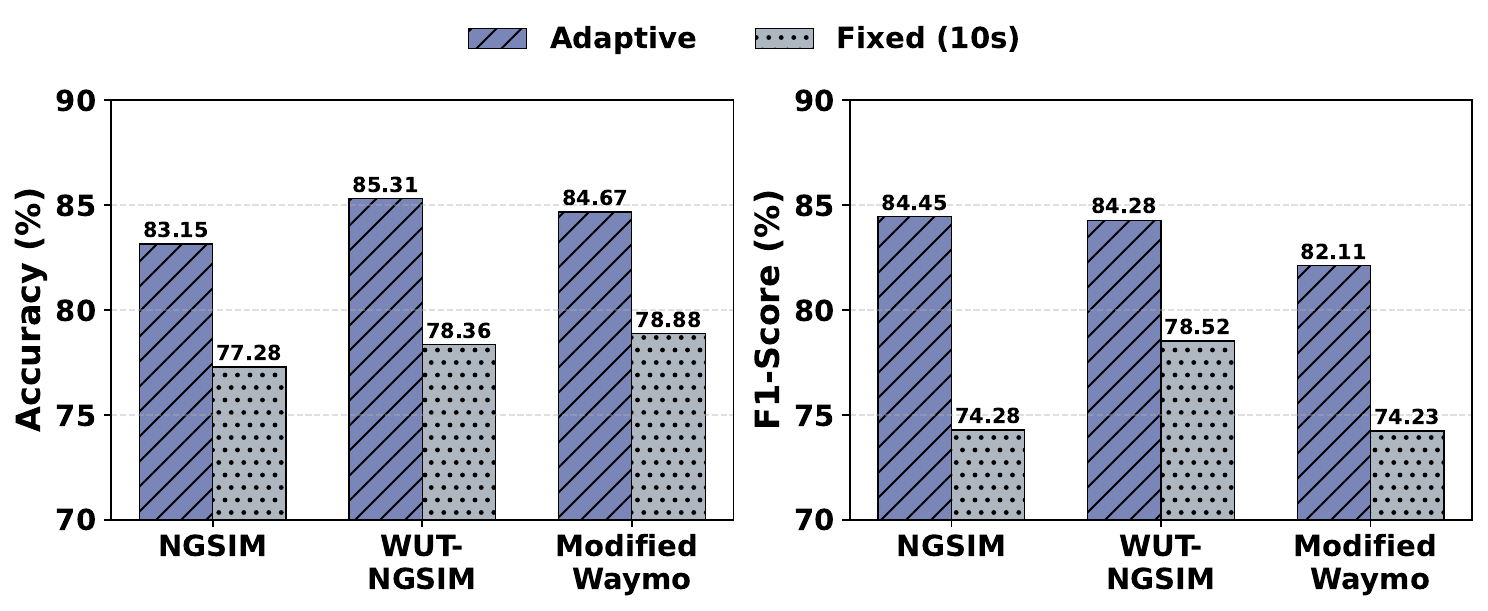}
    \caption{Comparison of adaptive and fixed observation window strategies across datasets.}
    \label{fig:adaptive}
\end{figure}

\begin{figure}[!t]
    \centering
    \includegraphics[width=0.7\linewidth]{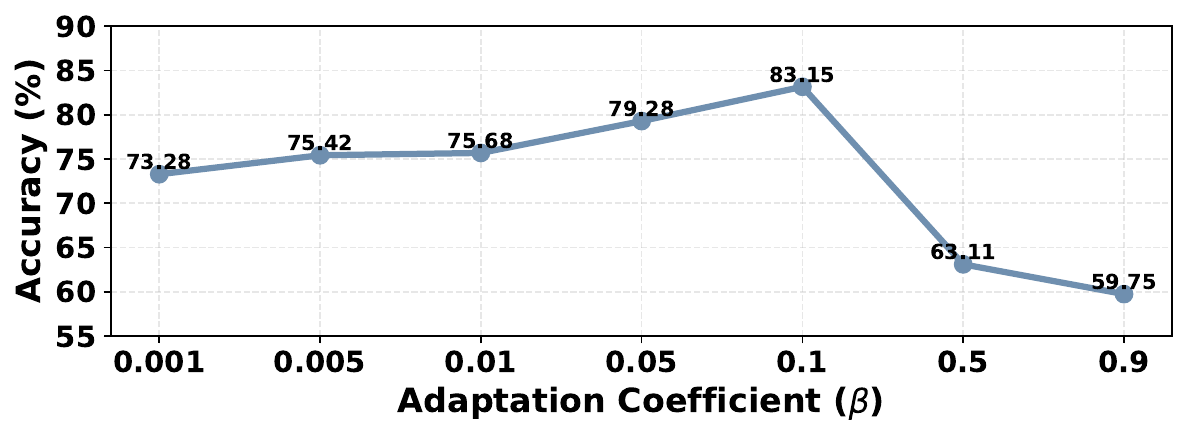}
    \caption{Sensitivity analysis of $\beta$ for an initial observation window of $T=10$ s.}
    \label{fig:beta_sensitivity}
\end{figure}

\paragraph{Aggregation and Weighting Ablation} To examine the contribution of multi-observer aggregation and the proposed weighting mechanisms, we compare single-observer assessment, conventional mean and median aggregation, and variants incorporating credibility or proximity independently. The results in Table~\ref{tab:aggregation_ablation} show that combining multiple observer reports improves assessment over relying on a single observer, while the weighting variants further enhance performance. Notably, Full PeerLens consistently achieves the strongest results across all three datasets, with accuracy exceeding 83\% and Macro-F1 exceeding 82\%. Its advantage over the individual ablation variants demonstrates that credibility and proximity weighting provide complementary information, and their integration yields a more reliable aggregation than either component alone or unweighted consensus.

\subsection{Effectiveness of Adaptive Observation Windows}

We compare the proposed adaptive observation-window strategy with a fixed 10~s window across datasets. Both the fixed-window and adaptive-window configurations use the same PeerLens scoring and aggregation pipeline; only the observation-window selection strategy differs. Figure~\ref{fig:adaptive} reports the results for the selected adaptation coefficient, $\beta=0.1$. The adaptive strategy achieves higher accuracy and F1-score than the fixed-window baseline across the three datasets, indicating that a dynamically selected observation horizon can better accommodate variations in traffic and driving behavior than a uniform temporal window.

\paragraph{Sensitivity Analysis of $\beta$}

We examine the sensitivity of the adaptation coefficient $\beta$ on NGSIM using $\{0.001,0.005,0.01,0.05,0.1,0.5,0.9\}$. To prevent the observation horizon from becoming excessively short or long, the adaptive window is constrained to 6--30~s. The lower bound preserves sufficient temporal context for behavioral assessment, whereas the upper bound limits the dilution of localized behavior over extended intervals. As shown in Figure~\ref{fig:beta_sensitivity}, performance varies non-monotonically with $\beta$. Accuracy increases from 73.28\% at $\beta=0.001$ to 83.15\% at $\beta=0.1$, and then decreases to 63.11\% and 59.75\% at $\beta=0.5$ and 0.9, respectively. This pattern suggests that the adaptation coefficient, as observer reports become increasingly unreliable, is a key adjustment to the observation window: overly aggressive or overly sluggish adaptation can produce windows less suitable for capturing the relevant behavioral context. An intermediate value provides a more effective balance, with $\beta=0.1$ achieving the highest accuracy among the evaluated settings. We therefore use $\beta=0.1$ in the subsequent experiments.

 \section{Conclusion}
\label{sec:conclusion}

Safe maneuvering requires reliable assessment of surrounding vehicle behavior, yet existing approaches often rely on coarse behavior categories and limited observation perspectives. To address these limitations, we proposed \textit{PeerLens}, a peer-based multi-observer framework that combines adaptive observation windows, SOM-based behavioral pattern discovery, and KL-divergence-based scoring to continuously assess driving behavior. Experimental evaluation on the NGSIM, WUT-NGSIM, and Modified Waymo datasets demonstrated consistent performance, achieving 82--85\% accuracy and macro-F1 across diverse traffic environments. The results further indicate the potential of multi-observer aggregation to improve the robustness of behavioral assessment. However, the evaluation relies on trajectory-based reconstruction, manually annotated risk labels, and simulated observer corruption, which may not fully capture the complexity of real-world cooperative deployments. Future work will focus on incorporating richer contextual information, such as road geometry, lane-level interactions, and environmental conditions, and investigating how PeerLens can be integrated with connected-vehicle systems to support cooperative and continuous driving-behavior assessment.


\bibliographystyle{elsarticle-num}  

\bibliography{references}






\end{document}